\documentclass[aps,prd,reprint,twocolumn,amsmath,amssymb,amsfonts,longbibliography,superscriptaddress]{revtex4-2}

\usepackage[T1]{fontenc}
\usepackage[utf8]{inputenc}
\usepackage{lmodern}
\usepackage{amsmath,amssymb,amsfonts,mathrsfs}
\usepackage{bm}
\usepackage{mathtools}
\usepackage{physics}
\usepackage{graphicx}
\usepackage{booktabs}
\usepackage{siunitx}
\usepackage{xcolor}
\usepackage{hyperref}
\usepackage{orcidlink}
\usepackage{url}

\usepackage{orcidlink}

\definecolor{navyblue}{rgb}{0.0, 0.0, 0.5}
\definecolor{ferrarired}{rgb}{1.0, 0.11, 0.0}
\definecolor{persianblue}{rgb}{0.11, 0.22, 0.73}
\usepackage{float}

\hypersetup{
	colorlinks=true,
	citecolor=blue,%
	linkcolor=ferrarired,%
	urlcolor=persianblue,%
	filecolor=blue,
	linktoc=page
}

\providecommand{\ii}{\mathrm{i}}
\providecommand{\dd}{\mathrm{d}}

\newcommand{\eps}{\epsilon}
\newcommand{\RR}{\mathcal{R}}

\begin{document}

\title{Exceptional points in the Schwarzschild Regge-pole spectrum}

\author{Mohamed \surname{Ould~El~Hadj}\,\orcidlink{0000-0002-8558-7992}}
\email{med.ouldelhadj@gmail.com}
\affiliation{No-affiliation}

\date{\today}

\begin{abstract}
	
	A localized perturbation of the Regge--Wheeler potential gives rise to exceptional points (EPs) in the Schwarzschild Regge-pole spectrum. We study axial gravitational perturbations with a delta-function defect at fixed real frequency, taking the complex angular momentum as the spectral variable. The resulting point-defect problem admits an exact spectral condition and supports discrete families of second-order EPs. As the defect is moved to large distances, their organization differs qualitatively from that of quasinormal-mode EPs induced by analogous localized perturbations. Rather than accumulating on the unperturbed Schwarzschild Regge poles, the EP sequences approach stationary points of the analytically continued reflection amplitude. Each asymptotic EP family consists of two interlaced subsequences associated with opposite signs of the critical coupling. The consecutive EP spacings alternate between two limiting values, while the spacing within each subsequence approaches twice their mean. The magnitude of the critical coupling approaches a finite nonzero value. We verify the characteristic square-root splitting and monodromy of second-order EPs, construct exceptional Regge trajectories as the real frequency is varied, and determine the global connectivity of the associated spectral sheets. For the first two families examined, the EPs connect neighboring Schwarzschild Regge poles. The individual Regge-pole residues exhibit an inverse-square-root divergence near an EP, consistently with the coalescence of two simple poles into a double pole of the scattering matrix. These results reveal an exceptional-point organization in complex angular momentum whose large-distance structure is controlled by analytically continued Schwarzschild scattering data.
		
\end{abstract}

\maketitle

\tableofcontents

% ============================================================
\section{Introduction}
\label{sec:introduction}
% ============================================================

Black holes imprint their resonant structure on both the dynamical response of the spacetime and stationary wave-scattering phenomena. In the former case, this structure is most prominently revealed by
the ringdown and its quasinormal modes, whereas at fixed real frequency it is reflected in scattering and absorption. Following the scattering-theory viewpoint emphasized by Chandrasekhar \cite{Chandrasekhar:1985kt}, these apparently different manifestations can be understood in terms of the analytic structure of the scattering matrix. This structure may be explored along two complementary complex directions. At fixed integer angular momentum, analytic continuation in frequency leads to the quasinormal-mode spectrum and underlies the spectral decomposition of the black-hole response \cite{Leaver:1986gd}. Conversely, at fixed real frequency, analytic continuation in angular momentum leads to the complex angular-momentum (CAM) plane, where the resonant structure is organized by Regge poles and their trajectories. Quasinormal modes and Regge poles thus provide two complementary spectral views of the same underlying scattering problem.

The CAM framework has its historical roots in diffraction theory, notably in the work of Sommerfeld \cite{Sommerfeld49} and in Watson's transformation of partial-wave expansions \cite{Watson18}. It was subsequently developed into a general framework for resonant scattering theory \cite{deAlfaro:1965zz,Newton:1982qc}. Its central advantage is to reorganize a partial-wave expansion according to the analytic structure of the scattering matrix: after transforming the discrete sum into a contour integral and deforming the contour in the complex angular-momentum plane, one separates the contributions of Regge-pole residues from nonpole background terms. CAM techniques have found applications in quantum scattering \cite{deAlfaro:1965zz,Newton:1982qc}, electromagnetism and optics \cite{Nus92,Grandy2000}, acoustics and seismology \cite{Uberall1992,AkiRichards2002}, and high-energy physics \cite{Collins77,Gribov69,BaronePredazzi2002}.

For black-hole scattering, the CAM program was developed in pioneering work by Andersson and Thylwe \cite{Andersson:1994rk,Andersson:1994rm}. Their analysis provided a particularly transparent physical interpretation of the Schwarzschild Regge poles in terms of surface waves propagating close to the unstable photon orbit, with the real and imaginary parts of the complex angular momentum governing, respectively, their phase propagation and attenuation. This interpretation was subsequently strengthened by the connection between Regge trajectories, unstable null geodesics, and the weakly damped quasinormal-mode spectrum \cite{Decanini:2002ha,Dolan:2009nk,Decanini:2009mu,Decanini:2010fz}.

The usefulness of the CAM description extends well beyond the identification of resonance poles. Regge-pole expansions have been used to reconstruct scalar, electromagnetic, and gravitational scattering amplitudes and to provide semiclassical descriptions of glory and orbiting phenomena \cite{Folacci:2019cmc,Folacci:2019vtt}. They have also proved particularly effective in black-hole absorption, where the Regge-pole content accounts for the oscillatory structure of the high-energy absorption cross section and relates it to the properties of unstable null geodesics \cite{Decanini:2010fz,Decanini:2011xi,Decanini:2011xw,OuldElHadj:2025hbl}. In the dynamical setting, Regge trajectories and their associated residues have been used to reorganize gravitational and electromagnetic radiation from perturbed Schwarzschild black holes \cite{Folacci:2018sef,Folacci:2020ekl}. The CAM framework has furthermore been extended to more general black-hole scattering problems, including electromagnetic--gravitational mode conversion in Reissner--Nordstr\"om spacetime \cite{OuldElHadj:2023anu} and scattering by dirty black holes \cite{Torres:2022fyf}. Beyond black holes, it has also been applied to horizonless compact objects, where additional Regge-pole families associated with surface and interior propagation enrich the scattering spectrum \cite{OuldElHadj:2019kji}, and more recently to a Debye-series description in which distinct families of Regge--Debye poles encode different scattering mechanisms \cite{OuldElHadj:2026ewh}. Taken together, these developments show that the CAM plane does not merely provide an alternative representation of a partial-wave expansion: it exposes a global analytic organization of the scattering problem, connecting resonance poles, semiclassical propagation, and observable wave phenomena.

At the same time, the stability of black-hole resonance spectra under perturbations has emerged as a problem in its own right. Since the early work of Nollert, it has been known that comparatively small modifications of an effective potential can produce large displacements of quasinormal frequencies, particularly for strongly damped overtones \cite{Nollert:1996rf}. This spectral sensitivity has attracted renewed attention in recent years, notably through pseudospectral analyses and studies of localized perturbations \cite{Jaramillo:2020tuu,Cheung:2021bol,Jaramillo:2021tmt,Destounis:2021lum}. Beyond the motion of individual resonances, these developments have also raised the question of how spectral instability is reflected in physical quantities constructed from the full response, including ringdown waveforms, scattering amplitudes, and absorption cross sections.

This problem is naturally embedded in the broader framework of non-self-adjoint spectral theory. Black-hole resonance problems describe open systems with radiative boundary conditions at the horizon and at infinity,
and their spectra may therefore display phenomena familiar from non-Hermitian physics, including eigenvalue repulsion, avoided crossings, and exceptional points (EPs). At an EP, two or more resonances and their associated states coalesce, producing a branch-point singularity and a multisheeted spectral structure \cite{Ding:2022juv}. Exceptional-point phenomena have recently attracted considerable attention in black-hole perturbation theory, especially in connection with quasinormal modes \cite{Cavalcante:2025abr,Motohashi:2024fwt,Yang:2025dbn,Oshita:2025ibu,PanossoMacedo:2025xnf,Nakamoto:2026lyo}.

The complementary CAM problem has also begun to be explored from this perspective. Torres studied the Regge-pole spectrum of a Schwarzschild black hole in the presence of a weak localized perturbation and found a substantial reorganization of the higher part of the spectrum in the complex angular-momentum plane, while the lowest Regge poles remained comparatively robust \cite{Torres:2023nqg}. At the same time, the associated scattering and absorption observables remained close to their unperturbed values, showing that a pronounced rearrangement of the Regge-pole spectrum need not translate directly into a comparable change of the observables. Related aspects of resonance migration were studied by Torres and Dolan using the analytically tractable P\"oschl--Teller potential and the Schwarzschild potential~\cite{Torres:2026uey}. By formulating the spectral flow as a dynamical system in the complex spectral plane, they identified attracting and repelling points that organize the resonance trajectories, together with special repelling points at which real-parameter branches can meet and reconnect.

A particularly direct realization of this spectral geometry occurs for localized point defects. In the Schwarzschild quasinormal-mode problem, a delta-function perturbation of the Regge--Wheeler potential leads to an exact spectral condition expressed through a normalized Wronskian \cite{OuldElHadj:2026vym}. The resulting spectral flow contains continuous branches of repelling points and discrete families of second-order EPs. These EPs exhibit the characteristic square-root unfolding and two-sheeted topology of a second-order branch point and, under global continuation, connect neighboring Schwarzschild quasinormal modes for the families examined. The extension of this analysis to the Zerilli spectrum has further revealed the breaking of Schwarzschild QNM isospectrality under identical localized perturbations, leading to parity-dependent exceptional-point sequences and parity-selective spectral degeneracies \cite{OuldElHadj:2026esa}.

The corresponding problem in the dual CAM description has a different analytic structure. At fixed real frequency, can two Regge poles coalesce at a second-order exceptional point? If so, how are these degeneracies distributed in the complex angular-momentum plane, which unperturbed Regge poles are connected by their spectral sheets, and what properties of the Schwarzschild scattering problem control their large-distance organization? Although both spectral problems originate from the same scattering matrix, their distinct analytic continuations need not lead to the same exceptional-point organization.

In the present work, we address these questions for axial gravitational perturbations of a Schwarzschild black hole. We add a localized delta-function defect of real strength $\epsilon$ to the Regge--Wheeler potential and keep the frequency $\omega>0$ real, while the complex angular momentum $\lambda=\ell+1/2$ plays the role of spectral variable. The point interaction leads to an exact spectral equation involving a normalized Wronskian constructed entirely from the unperturbed Schwarzschild solutions. Its stationary points define continuous repelling-point branches, along which second-order exceptional points occur at discrete locations with real critical coupling.

The large-distance behavior reveals a structure that differs fundamentally from its frequency-plane counterpart. As the defect is moved outward, the repelling-point branches and the associated EP sequences do not accumulate on the unperturbed Schwarzschild Regge poles. Instead, they approach stationary points of the analytically continued reflection amplitude. Each EP family asymptotically separates into two interlaced subsequences with opposite signs of the critical coupling. Measured in the dimensionless tortoise coordinate $\mathcal{R}=r_*(r_0)/M$, the spacing within each subsequence tends to $2\pi/\widehat{\omega}$, while the mean spacing of consecutive EPs tends to $\pi/\widehat{\omega}$, where $\widehat{\omega}=2M\omega$. The modulus of the reflection amplitude at the stationary point fixes the limiting magnitude of the critical coupling and contributes to the relative displacement of the two subsequences, while its phase determines their overall offset. In contrast with the quasinormal-mode problem, the critical coupling therefore approaches a finite nonzero magnitude as the perturbation is moved to large distance.

We also examine the local and global geometry associated with these degeneracies. Near a second-order EP, the two Regge poles display the expected square-root splitting, together with crossing and avoided-crossing structures and the exchange of the two spectral sheets under encircling. Continuing the EPs as the real frequency is varied defines exceptional Regge trajectories, distinct from the ordinary Schwarzschild Regge trajectories. Conversely, continuation in the perturbation strength toward the unperturbed limit identifies the global connectivity of the sheets. For the first two families examined, the exceptional points repeatedly connect neighboring Schwarzschild Regge poles. The corresponding spectral migration is further characterized by the arclengths of the two branches. Finally, the individual Regge-pole residues exhibit an inverse-square-root divergence as the degeneracy is approached, consistently with the coalescence of two simple poles into a double pole of the scattering matrix.

A clear distinction thus emerges between the local organization of the exceptional-point sequences and their global spectral connectivity. For the families examined, the unperturbed Schwarzschild Regge poles determine the endpoints of the sheets connected through the exceptional points, whereas stationary points of the analytically continued reflection amplitude govern the large-distance accumulation of those exceptional points. This distinction is the central feature of the CAM problem studied here and shows how exceptional-point geometry is embedded in the analytic structure of Schwarzschild scattering.

The paper is organized as follows. In Sec.~\ref{sec:formalism}, we formulate the CAM spectral problem for the locally perturbed Regge--Wheeler equation and derive the exact exceptional-point conditions. In Sec.~\ref{sec:asymptotics}, we develop the large-distance analysis and obtain the asymptotic organization of the repelling-point and EP sequences. Section~\ref{sec:numerical_results} presents the numerical method and tests these predictions. In Sec.~\ref{sec:local_topology}, we examine the local spectral geometry and the monodromy around an exceptional point. Section~\ref{sec:global_structure} is devoted to exceptional Regge trajectories, global Regge-pole connectivity, and spectral arclengths. In Sec.~\ref{sec:residues}, we analyze the behavior of the Regge-pole residues and the emergence of a double pole at the degeneracy. We conclude in Sec.~\ref{sec:discussion} with a discussion of the main results and possible extensions.

Throughout this article, we adopt units such that $G=c=1$ and assume a harmonic time dependence of the form $e^{-\ii\omega t}$. The frequency $\omega>0$ is treated as a real parameter, while the angular momentum is analytically continued into the complex plane.

% ============================================================
\section{CAM spectral problem with a local perturbation}
\label{sec:formalism}
% ============================================================

In this section, we briefly recall the main ingredients of the Schwarzschild Regge-pole problem and establish the notation and conventions used throughout the article. We then introduce a localized perturbation of the Regge--Wheeler potential and derive the exact spectral equation governing the perturbed Regge poles. Finally, we define repelling points in the complex angular-momentum plane and establish their relation to second-order exceptional points.

% ------------------------------------------------------------
\subsection{Axial perturbations of the Schwarzschild black hole}
\label{subsec:schw_CAM}
% ------------------------------------------------------------

We consider axial gravitational perturbations of a Schwarzschild black hole of mass $M$. The exterior geometry is described by
\begin{equation}
ds^2=-f(r)dt^2+f(r)^{-1}dr^2+r^2 d\sigma_2^2, 
\end{equation}
where $f(r)=1-2M/r$ and $d\sigma_2^2=\dd\theta^2+\sin^2\theta\,\dd\varphi^2$ is the line element on the unit two-sphere \(S^2\). The Schwarzschild coordinates satisfy \(t\in (-\infty,+\infty)\), \(r\in (2M,+\infty) \), \(\theta\in[0,\pi]\), and \(\varphi\in[0,2\pi]\).

After separation of variables, the radial mode function $\phi_{\omega\ell}(r)$, with $\ell=2,3,\ldots$, satisfies the Regge--Wheeler equation
\begin{equation}
	\left[ \frac{\dd^2}{\dd r_*^2} + \omega^2 - V_\ell(r) \right] \phi_{\omega\ell}(r) = 0,
	\label{eq:RW_CAM}
\end{equation}
where the Regge--Wheeler potential is
\begin{equation}
V_\ell(r)=f(r)\left[\frac{\ell(\ell+1)}{r^2} -  \frac{6M}{r^3}\right].
\end{equation}

In Eq.~\eqref{eq:RW_CAM}, the Regge-Wheeler coordinate $r_*$ is defined in terms of the radial Schwarzschild coordinate
\begin{equation}
\frac{\dd r_*}{\dd r} =f(r)^{-1} 
\end{equation}
and is explicitly given, up to an arbitrary additive constant, by
\begin{equation}
r_*(r)= r + 2M \ln\left(\frac{r}{2M}-1\right) + r_*^{(0)}. 
\end{equation}
Unless otherwise specified, this additive constant is taken to vanish. The function $r_*=r_*(r)$ provides a bijection from $(2M,+\infty)$ to $(-\infty,+\infty)$. Thus, the event horizon
and spatial infinity correspond to $r_*\to-\infty$ and $r_*\to+\infty$, respectively.

We introduce the two standard homogeneous solutions $\phi_{\omega\ell}^{\rm in}$ and $\phi_{\omega\ell}^{\rm up}$. The former is purely ingoing at the event horizon, whereas the latter is purely outgoing at spatial infinity. Their asymptotic behaviors are defined by
\begin{equation}
	\phi_{\omega\ell}^{\rm in}(r_*)
	\sim
	\begin{cases}
		e^{-\ii\omega r_*},
		& r_*\to-\infty,
		\\[1mm]
		A_\ell^{(-)}(\omega)e^{-\ii\omega r_*}
		+
		A_\ell^{(+)}(\omega)e^{+\ii\omega r_*},
		& r_*\to+\infty ,
	\end{cases}
	\label{eq:in_CAM}
\end{equation}
and
\begin{equation}
	\phi_{\omega\ell}^{\rm up}(r_*)
	\sim
	\begin{cases}
		B_\ell^{(-)}(\omega)e^{-\ii\omega r_*}
		+
		B_\ell^{(+)}(\omega)e^{+\ii\omega r_*},
		& r_*\to-\infty,
		\\[1mm]
		e^{+\ii\omega r_*},
		& r_*\to+\infty .
	\end{cases}
	\label{eq:up_CAM}
\end{equation}
Here $A_\ell^{(\pm)}(\omega)$ and $B_\ell^{(\pm)}(\omega)$ are complex scattering amplitudes.

The Wronskian of these two solutions is defined by
\begin{equation}
	W_\ell(\omega) = \phi_{\omega\ell}^{\rm in} \frac{\dd\phi_{\omega\ell}^{\rm up}}{\dd r_*} - \frac{\dd\phi_{\omega\ell}^{\rm in}}{\dd r_*} \phi_{\omega\ell}^{\rm up}.
	\label{eq:Wronskian_CAM}
\end{equation}
The Wronskian is independent of $r_*$. Evaluating it in either asymptotic region gives
\begin{equation}
	W_\ell(\omega) = 2\ii\omega A_\ell^{(-)}(\omega)
	= 2\ii\omega B_\ell^{(+)}(\omega).
	\label{eq:Wronskian_amplitudes_CAM}
\end{equation}

We now analytically continue the angular momentum according to $\ell=\lambda-1/2$, with $\lambda\in\mathbb C$. At fixed real frequency, the Schwarzschild Regge poles are the complex values $\lambda_n(\omega)$ for which the ingoing and upgoing solutions become linearly dependent. They are therefore determined by
\begin{equation}
	W_{\lambda-1/2}(\omega)=0.
	\label{eq:Schwarzschild_RP_condition}
\end{equation}
Equivalently, they are the zeros in the CAM plane of the incoming amplitude 
\begin{equation}
A_{\lambda-1/2}^{(-)}(\omega) =  0. 
\end{equation}
We label the Regge poles in the first quadrant of the CAM plane by $n=0,1,2,\ldots$, with $n=0$ denoting the fundamental Regge pole.

We also introduce the analytically continued reflection amplitude
\begin{equation}
	\mathfrak R_{\lambda-1/2}(\omega) = \frac{A_{\lambda-1/2}^{(+)}(\omega)} {A_{\lambda-1/2}^{(-)}(\omega)}.
\end{equation}
It is directly related, up to the usual angular-momentum-dependent phase factor, to the analytically continued $S$-matrix element~\cite{Matzner:1977dn,Matzner:1978,Handler1980}. Although we shall refer to $\mathfrak R_{\lambda-1/2}$ as a reflection amplitude, its squared modulus away from the physical integer values of $\ell$ is not to be interpreted as a reflection probability. Its analytic structure in the CAM plane will play a central role in Sec.~\ref{sec:asymptotics}.

% ------------------------------------------------------------
\subsection{Localized perturbation and exact spectral equation}
\label{subsec:exact_delta}
% ------------------------------------------------------------

We follow here the point-defect construction developed for the Schwarzschild quasinormal-mode problem in Ref.~\cite{OuldElHadj:2026vym}, adapting it to the CAM spectral problem considered in the present work. The essential difference is that the frequency is now kept real, while the angular momentum is analytically continued into the complex plane and plays the role of spectral variable.

We introduce a localized delta-function perturbation of real strength $\epsilon$, with dimensions of inverse length, at $r_*=r_{0*}$, so that
\begin{equation}
	V_{\lambda-1/2}(r_*) \longrightarrow V_{\lambda-1/2}(r_*) + \epsilon\,\delta(r_*-r_{0*}).
	\label{eq:delta_perturbation_CAM}
\end{equation}
Here $r_{0*}=r_*(r_0)$ denotes the tortoise-coordinate location of the perturbation. For the large-distance analysis developed below, we shall also use the dimensionless quantity
$\mathcal R=r_{0*}/M$.

The corresponding radial equation is therefore
\begin{equation}
	\left[ \frac{\dd^2}{\dd r_*^2} +\omega^2 -V_{\lambda-1/2}(r) -\epsilon\,\delta(r_*-r_{0*}) \right] \phi_{\omega\lambda}^{(\epsilon)}(r_*) =0.
	\label{eq:perturbed_RW_CAM}
\end{equation}

A perturbed Regge-pole mode is required to satisfy the same ingoing and outgoing boundary conditions at the event horizon and spatial infinity, respectively, as in the unperturbed problem. Away from the location of the defect, the radial equation is homogeneous, and the solution can therefore be written in terms of the unperturbed modes as
\begin{equation}
	\phi_{\omega\lambda}^{(\eps)}(r_*) = \begin{cases} C_{\rm in}\, \phi_{\omega,\lambda-1/2}^{\rm in}(r_*), & r_*<r_{0*}, \\[1mm] C_{\rm up}\, \phi_{\omega,\lambda-1/2}^{\rm up}(r_*), & r_*>r_{0*}. \end{cases}
	\label{eq:perturbed_piecewise_CAM}
\end{equation}
The radial function is continuous at $r_{0*}$, whereas its first derivative has the jump $\partial_{r_*}\phi|_{r_{0*}^{+}} -\partial_{r_*}\phi|_{r_{0*}^{-}} =\eps\,\phi(r_{0*})$. Combining the continuity and jump conditions gives the exact Regge-pole condition
\begin{equation}
	W_{\lambda-1/2}(\omega)
	-\epsilon\,\phi_{\omega,\lambda-1/2}^{\rm in}(r_{0*})
	\phi_{\omega,\lambda-1/2}^{\rm up}(r_{0*})=0.
	\label{eq:exact_spectral_CAM}
\end{equation}
Provided that neither homogeneous solution vanishes at $r_{0*}$, this condition can be written in the normalized form
\begin{equation}
	D(\lambda,\epsilon;\omega,r_0)
	= F(\lambda;\omega,r_0)-\epsilon=0,
	\label{eq:D_CAM}
\end{equation}
where the normalized Wronskian is
\begin{equation}
	F(\lambda;\omega,r_0)
	= \frac{W_{\lambda-1/2}(\omega)}
	{\phi_{\omega,\lambda-1/2}^{\rm in}(r_{0*})
		\phi_{\omega,\lambda-1/2}^{\rm up}(r_{0*})}.
	\label{eq:F_CAM}
\end{equation}
No expansion in the perturbation strength is involved in Eq.~\eqref{eq:D_CAM}; for the delta-function defect, the normalized spectral condition is exact wherever $F$ is defined by Eq.~\eqref{eq:F_CAM}.

The normalized Wronskian $F$ is constructed entirely from the unperturbed Schwarzschild solutions. It is invariant under independent multiplicative rescalings of the ingoing and upgoing modes and is therefore independent of their normalization. The effect of the local perturbation is thus encoded through the simple level-set condition $F=\epsilon$ in the complex angular-momentum plane. In the unperturbed limit $\epsilon=0$, the normalized spectral equation reduces to $F(\lambda;\omega,r_0)=0$, which, within its domain of validity, is equivalent to Eq.~\eqref{eq:Schwarzschild_RP_condition}.

For fixed real $\omega$ and fixed $r_0$, the roots of Eq.~\eqref{eq:D_CAM} trace trajectories in the complex angular-momentum plane as the real perturbation strength $\epsilon$ is varied. Differentiating the spectral equation along a regular trajectory gives
\begin{equation}
	\frac{d\lambda}{d\epsilon} = \frac{1}{F_\lambda(\lambda;\omega,r_0)},
	\label{eq:CAM_spectral_flow}
\end{equation}
where $F_\lambda=\partial F/\partial\lambda$. The migration of the perturbed Regge poles may therefore be viewed as a spectral flow generated by the complex vector field $1/F_\lambda$. Its singular points, defined by $F_\lambda=0$, are the repelling points discussed in the following subsection.

% ------------------------------------------------------------
\subsection{Repelling points and exceptional points}
\label{subsec:CAM_EP_definition}
% ------------------------------------------------------------

At fixed $(\omega,r_0)$, a repelling point $\lambda_r$ is defined as a stationary point of the normalized Wronskian in the CAM plane,
\begin{equation}
	F_\lambda(\lambda_r;\omega,r_0)=0.
	\label{eq:repelling_CAM}
\end{equation}
For a simple zero of $F_\lambda$, the vector field $1/F_\lambda$ has a simple pole at $\lambda_r$, and nearby Regge-pole trajectories are strongly deflected. This motivates the terminology \emph{repelling point}.

For a generic repelling point, $F(\lambda_r;\omega,r_0)$ is complex. If the perturbation strength were allowed to take complex values, choosing $\epsilon=F(\lambda_r;\omega,r_0)$ would place this stationary point on the perturbed spectrum. In the present problem, however, $\epsilon$ is restricted to be real. A repelling point therefore corresponds to an exceptional point of the real two-parameter model only when
\begin{equation}
	\Im F(\lambda_r;\omega,r_0)=0.
	\label{eq:EP_reality_CAM}
\end{equation}
We then denote the corresponding quantities by $\lambda_{\rm EP}$ and $r_{\rm EP}$, and the critical perturbation strength is $\epsilon_{\rm EP}=\Re F(\lambda_{\rm EP};\omega,r_{\rm EP})$.

The relation between these conditions and a double Regge pole follows directly from the factorized form of the perturbed Wronskian. Defining $P(\lambda;\omega,r_0)=\phi_{\omega,\lambda-1/2}^{\rm in}(r_{0*})\phi_{\omega,\lambda-1/2}^{\rm up}(r_{0*})$, the Wronskian of the perturbed ingoing and upgoing solutions, with the same asymptotic normalizations as in the unperturbed problem, takes the form
\begin{equation}
	W_{\lambda-1/2}^{(\epsilon)}(\omega;r_0)=P(\lambda;\omega,r_0)D(\lambda,\epsilon;\omega,r_0).
	\label{eq:factorized_W_CAM}
\end{equation}
At an exceptional point, $D=0$ and $D_\lambda=F_\lambda=0$. Hence both the perturbed Wronskian and its first derivative with respect to $\lambda$ vanish. Within the domain of validity of the normalized spectral equation, $F_{\lambda\lambda}(\lambda_{\rm EP};\omega,r_{\rm EP})\neq0$ implies that $\partial_\lambda^2W^{(\epsilon)}_{\lambda-1/2}=PF_{\lambda\lambda}\neq0$ at the degeneracy. The perturbed Wronskian therefore possesses a zero of algebraic multiplicity two. At the same value of $\lambda$, the two boundary-condition solutions become linearly dependent and define a single resonant state, up to an overall normalization. The algebraic multiplicity is therefore two, whereas the geometric multiplicity is one. The degeneracy thus corresponds to a second-order exceptional point of the CAM spectral problem.

% ------------------------------------------------------------
\subsection{Local square-root structure}
\label{subsec:CAM_local_structure}
% ------------------------------------------------------------

The same universal square-root structure that governs the local unfolding of Schwarzschild quasinormal-mode exceptional points in Ref.~\cite{OuldElHadj:2026vym} also has a direct counterpart in the CAM spectrum. Starting from the exact equation \eqref{eq:D_CAM}, we introduce, at fixed $\omega$, the local displacements $\delta\lambda=\lambda-\lambda_{\rm EP}$, $\delta\epsilon=\epsilon-\epsilon_{\rm EP}$, and $\delta r_0=r_0-r_{\rm EP}$. Expanding around a nondegenerate second-order EP gives, to leading order,
\begin{equation}
	0 \simeq \frac{1}{2} F_{\lambda\lambda}^{\rm EP} (\delta\lambda)^2 + F_{r_0}^{\rm EP}\delta r_0 - \delta\epsilon.
	\label{eq:local_normal_form_CAM}
\end{equation}
The two local Regge-pole branches therefore behave as
\begin{equation}
	\lambda_\pm \simeq \lambda_{\rm EP} \pm \left[ \frac{ 2\left( \delta\epsilon - F_{r_0}^{\rm EP}\delta r_0 \right) }{ F_{\lambda\lambda}^{\rm EP} } \right]^{1/2}.
	\label{eq:sqrt_CAM}
\end{equation}

Thus, at $r_0=r_{\rm EP}$, the Regge-pole separation $\Delta\lambda=\lambda_+-\lambda_-$ satisfies $|\Delta\lambda|\propto|\delta\epsilon|^{1/2}$, whereas at $\epsilon=\epsilon_{\rm EP}$ one has $|\Delta\lambda|\propto|\delta r_0|^{1/2}$, provided that $F_{r_0}^{\rm EP}\neq0$. The hyperbolic unfoldings and the exchange of the two spectral sheets examined in Sec.~\ref{sec:local_topology} are different manifestations of this same local square-root structure.

% ============================================================
\section{Large-distance organization of exceptional points}
\label{sec:asymptotics}
% ============================================================

We now investigate the exceptional-point structure when the localized perturbation is moved to large distances from the black hole. Throughout this section, we keep the frequency $\omega$ fixed. We introduce the reduced frequency $\widehat{\omega}=2M\omega$ and use the dimensionless tortoise location $\RR=r_{0*}/M$ defined above.

The purpose of the analysis is threefold. We first determine the large-distance limit of the repelling-point branches in the CAM plane. We then derive the asymptotic spatial distribution of the exceptional points along these branches. Finally, we determine the asymptotic behavior of the critical coupling required to reach the degeneracy.

% ------------------------------------------------------------
\subsection{Far-field form of the normalized Wronskian}
\label{subsec:far_field_F}
% ------------------------------------------------------------

We first determine the large-distance form of the normalized Wronskian. At fixed real frequency, the asymptotic ingoing and outgoing waves admit the expansions
\begin{equation}
e^{\pm\ii\omega r_*} \left[ 1\pm\frac{\ii(\lambda^2-1/4)}{2\omega r} +O(r^{-2}) \right].
\end{equation}
It follows that the upgoing solution behaves as
\begin{equation}
\phi_{\omega,\lambda-1/2}^{\rm up} =e^{+\ii\omega r_*} \left[ 1+\frac{\ii(\lambda^2-1/4)}{2\omega r} +O(r^{-2}) \right],
\end{equation}
whereas the ingoing solution behaves as
\begin{align}
	&\phi_{\omega,\lambda-1/2}^{\rm in} = A_{\lambda-1/2}^{(-)}(\omega) e^{-\ii\omega r_*} \left[ 1- \frac{\ii(\lambda^2-1/4)}{2\omega r} + O(r^{-2}) \right] \nonumber\\
	&\hspace{0pt}+ A_{\lambda-1/2}^{(+)}(\omega) e^{+i\omega r_*} \left[ 1+ \frac{i(\lambda^2-1/4)}{2\omega r} + O(r^{-2}) \right].
\end{align}

Away from the unperturbed Regge poles, using $W_{\lambda-1/2}(\omega) =2\ii\omega A_{\lambda-1/2}^{(-)}(\omega)$ in the definition of the normalized Wronskian gives
\begin{equation}
	F(\lambda;\omega,r_0) = \frac{2\ii\omega} { 1+\mathfrak R_{\lambda-1/2}(\omega) e^{2\ii\omega r_{0*}} \left[ 1+\frac{\ii(\lambda^2-1/4)}{\omega r_0} \right]+O(r_0^{-2}) }.
	\label{eq:F_asymptotic_CAM}
\end{equation}
Using the dimensionless variables introduced above, and provided that the leading-order denominator remains bounded away from zero, we obtain
\begin{equation}
	F(\lambda;\omega,r_0) \sim \frac{2\ii\omega} { 1+ \mathfrak R_{\lambda-1/2}(\omega) e^{\ii\widehat{\omega}\mathcal R} }.
	\label{eq:F_leading_CAM}
\end{equation}

Equation~\eqref{eq:F_leading_CAM} contains the essential large-distance structure of the CAM problem. Since $\omega$ is real and fixed, the propagation factor $e^{\ii\widehat{\omega}\mathcal R}$ has unit modulus and carries no dependence on $\lambda$. Consequently, differentiation with respect to the CAM spectral variable acts, at leading order, only on the analytically continued reflection amplitude $\mathfrak R_{\lambda-1/2}(\omega)$.

% ------------------------------------------------------------
\subsection{Accumulation of the repelling-point branches}
\label{subsec:RP_accumulation}
% ------------------------------------------------------------

Differentiating Eq.~\eqref{eq:F_asymptotic_CAM} with respect to $\lambda$ gives, at leading order,
\begin{equation}
	F_\lambda(\lambda;\omega,r_0) = -\frac{ 2\ii\omega\,e^{\ii\widehat{\omega}\mathcal R} \partial_\lambda\mathfrak R_{\lambda-1/2}(\omega) }{ \left[ 1+\mathfrak R_{\lambda-1/2}(\omega) e^{\ii\widehat{\omega}\mathcal R} \right]^2 } +O(r_0^{-1}).
	\label{eq:F_lambda_asymptotic_CAM}
\end{equation}
The repelling-point condition $F_\lambda=0$ therefore requires, for a branch possessing a finite large-distance limit in this regular domain,
\begin{equation}
	\left. \frac{\partial}{\partial\lambda} \mathfrak R_{\lambda-1/2}(\omega) \right|_{\lambda=\lambda_\infty}=0.
	\label{eq:R_stationary_CAM}
\end{equation}
Thus, for such a repelling-point branch,
\begin{equation}
	\lambda_r(\mathcal R)\longrightarrow\lambda_\infty \qquad (\mathcal R\rightarrow\infty),
	\label{eq:lambda_repelling_limit}
\end{equation}
the accumulation point $\lambda_\infty$ is a stationary point of the analytically continued reflection amplitude.

The possibility of accumulation on a simple unperturbed Regge pole can be excluded directly from the far-field expression for $F$ before dividing by $A_{\lambda-1/2}^{(-)}$. At a simple Regge pole $\lambda_{\rm RP}$, one obtains
\begin{equation}
	F_\lambda(\lambda_{\rm RP};\omega,r_0) = \frac{ 2\ii\omega\, \partial_\lambda A_{\lambda_{\rm RP}-1/2}^{(-)}(\omega) }{ A_{\lambda_{\rm RP}-1/2}^{(+)}(\omega) } e^{-\ii\widehat{\omega}\mathcal R} \left[1+O(r_0^{-1})\right].
	\label{eq:F_lambda_at_RP_CAM}
\end{equation}
Since the propagation factor has unit modulus and the asymptotic expansion is locally uniform, $F_\lambda$ remains bounded away from zero in a sufficiently small neighborhood of $\lambda_{\rm RP}$ at large distances. Consequently, a repelling-point branch cannot accumulate on a simple unperturbed Regge pole.

This behavior differs qualitatively from that of the corresponding frequency-plane problem, where the distant repelling-point branches accumulate on the unperturbed Schwarzschild quasinormal-mode frequencies. The large-distance organization of the repelling-point branches in the CAM plane is therefore controlled by the stationary structure of the analytically continued reflection amplitude, rather than by the unperturbed Regge poles themselves.

The first correction to Eq.~\eqref{eq:lambda_repelling_limit} follows from the subleading term in Eq.~\eqref{eq:F_asymptotic_CAM}. We assume that the stationary point is nondegenerate, $\mathfrak R'_\infty=0$ and $\mathfrak R''_\infty\neq0$, where primes denote differentiation with respect to $\lambda$ and $\mathfrak R_\infty=\mathfrak R_{\lambda_\infty-1/2}(\omega)$. Differentiating the denominator in Eq.~\eqref{eq:F_asymptotic_CAM} and expanding around $\lambda_\infty$ gives
\begin{equation}
	\lambda_r-\lambda_\infty = -\frac{ 2\ii\lambda_\infty\mathfrak R_\infty }{ \omega r_0\mathfrak R''_\infty } +O(r_0^{-2}).
\end{equation}
The repelling-point branch then has the asymptotic form
\begin{equation}
	\lambda_r(\mathcal R) = \lambda_\infty+\frac{a}{\mathcal R} +O\!\left( \frac{\ln\mathcal R}{\mathcal R^2} \right),
	\label{eq:lambda_repelling_asymptotic}
\end{equation}
where
\begin{equation}
	a= -\frac{ 4\ii\lambda_\infty\mathfrak R_\infty }{ \widehat{\omega}\mathfrak R''_\infty }.
	\label{eq:a_CAM}
\end{equation}
The logarithm in the remainder arises from expressing the Schwarzschild radial coordinate $r_0$ in terms of the tortoise coordinate $\mathcal R=r_{0*}/M$.

The exceptional points form a discrete subset of these continuous repelling-point branches. They therefore approach the same accumulation point and satisfy
\begin{equation}
	\mathcal R(\lambda_{\rm EP}-\lambda_\infty) \longrightarrow a \qquad (\mathcal R\rightarrow\infty).
	\label{eq:lambda_EP_accumulation_test}
\end{equation}
In particular, the two real-coupling EP subsequences derived below share the same accumulation law at this order.

% ------------------------------------------------------------
\subsection{Asymptotic exceptional-point sequences}
\label{subsec:EP_sequences}
% ------------------------------------------------------------

Because $\lambda_\infty$ is a stationary point of the analytically continued reflection amplitude, the displacement $\lambda_r-\lambda_\infty=O(\mathcal R^{-1})$ changes $\mathfrak R_{\lambda_r-1/2}(\omega)$ only at order $\mathcal R^{-2}$. For $\mathfrak R_\infty\neq0$, we write $\mathfrak R_\infty=\rho e^{\ii\delta}$, where $\rho=|\mathfrak R_\infty|$ and $\delta=\arg\mathfrak R_\infty$.

Evaluating the normalized Wronskian along the repelling-point branch gives, at leading order,
\begin{equation}
	F\!\left(\lambda_r(\mathcal R);\omega,r_0\right) \sim \frac{2\ii\omega}{1+\rho e^{\ii\theta}}, \qquad \theta=\widehat{\omega}\mathcal R+\delta .
	\label{eq:F_repelling_asymptotic}
\end{equation}

A real-coupling exceptional point is obtained when the value of $F$ along the repelling-point branch crosses the real axis. Using Eq.~\eqref{eq:F_repelling_asymptotic}, we obtain, at leading order,
\begin{equation}
\Im F \simeq \frac{2\omega(1+\rho\cos\theta)} {1+2\rho\cos\theta+\rho^2}.
\end{equation}
Away from the singularities of this expression, the reality condition therefore gives
\begin{equation}
	\cos\theta=-\frac{1}{\rho}.
	\label{eq:EP_reality_asymptotic}
\end{equation}

For $\rho<1$, the reality condition cannot be satisfied at sufficiently large distances. The limiting case $\rho=1$ is singular at leading order and requires the subleading term in Eq.~\eqref{eq:F_asymptotic_CAM}. Along the repelling-point branch, one has
\begin{equation}
\Re\left(\frac{2\ii\omega}{F}\right) \geq \frac{\Im(\lambda_\infty^2)}{\omega r_0} +O(r_0^{-2}) \qquad (\rho=1).
\end{equation}
Since $\Im(\lambda_\infty^2)>0$ for accumulation points in the first quadrant of the CAM plane, the reality condition cannot be satisfied in this limiting case either. Thus, for the first-quadrant accumulation points considered here, asymptotic real-coupling EP sequences require $\rho>1$.

Defining $\alpha=\arccos(-1/\rho)$, with $\pi/2<\alpha<\pi$, the two roots of the leading-order reality condition are simple and persist under the subleading far-field corrections. They generate two interlaced EP subsequences,
\begin{equation}
	\mathcal R_{k,\pm} = \frac{2\pi k\pm\alpha-\delta}{\widehat{\omega}} + O(k^{-1}).
	\label{eq:EP_locations_CAM}
\end{equation}

Exceptional points belonging to the same subsequence satisfy
\begin{equation}
	\mathcal R_{k+1,\pm}-\mathcal R_{k,\pm} \longrightarrow \frac{2\pi}{\widehat{\omega}}.
	\label{eq:same_sign_spacing_CAM}
\end{equation}

When the two subsequences are ordered by increasing $\mathcal R$, the complete EP sequence displays two alternating spacings,
\begin{equation}
	\mathcal R_{k,+}-\mathcal R_{k,-} \longrightarrow \frac{2\alpha}{\widehat{\omega}},
	\label{eq:spacing_minus_plus_CAM}
\end{equation}
and
\begin{equation}
	\mathcal R_{k+1,-}-\mathcal R_{k,+} \longrightarrow \frac{2(\pi-\alpha)}{\widehat{\omega}}.
	\label{eq:spacing_plus_minus_CAM}
\end{equation}

Their arithmetic mean approaches
\begin{equation}
	\overline{\Delta\mathcal R} \longrightarrow \frac{\pi}{\widehat{\omega}}.
	\label{eq:mean_spacing_CAM}
\end{equation}

The occurrence of two alternating spacings is therefore not a consequence of the alternating sign of $\epsilon_{\rm EP}$ established below. Rather, it follows from the existence of two distinct solutions of Eq.~\eqref{eq:EP_reality_asymptotic} within each period of the far-field phase. When $\rho\gg1$, one has $\alpha\rightarrow\pi/2$, and the two spacings both approach $\pi/\widehat{\omega}$.

% ------------------------------------------------------------
\subsection{Saturation of the critical coupling}
\label{subsec:critical_coupling_saturation}
% ------------------------------------------------------------

The same far-field expression also determines the perturbation strength required to reach an exceptional point. At the real-axis crossings, Eq.~\eqref{eq:EP_reality_asymptotic} gives $\cos\theta=-1/\rho$, and hence
\begin{equation}
\sin\theta=\pm\frac{\sqrt{\rho^2-1}}{\rho}.
\end{equation}
Evaluating Eq.~\eqref{eq:F_repelling_asymptotic} under this condition gives
\begin{equation}
	\epsilon_{\rm EP}^{(\pm)} \longrightarrow \pm\epsilon_\infty, \qquad \epsilon_\infty = \frac{2\omega}{\sqrt{\rho^2-1}}.
	\label{eq:epsilon_infinity_CAM}
\end{equation}
Thus,
\begin{equation}
	\left|\epsilon_{\rm EP}^{(\pm)}\right| \longrightarrow \epsilon_\infty\neq0.
	\label{eq:epsilon_saturation_CAM}
\end{equation}

For a repelling-point family $n$, let $\lambda_\infty^{(n)}$ denote a solution of Eq.~\eqref{eq:R_stationary_CAM}, and define $\mathfrak R_\infty^{(n)} =\mathfrak R_{\lambda_\infty^{(n)}-1/2}(\omega)$ and $\rho_n=|\mathfrak R_\infty^{(n)}|$. The limiting magnitude of the critical coupling for a family with $\rho_n>1$ is then
\begin{equation}
	\epsilon_\infty^{(n)} = \frac{2\omega}{\sqrt{\rho_n^2-1}}.
	\label{eq:epsilon_infinity_family_CAM}
\end{equation}

The first finite-distance correction also follows from
Eq.~\eqref{eq:F_asymptotic_CAM}. Since
\begin{equation}
	\frac{1}{\omega r_0} = \frac{2}{\widehat{\omega}\mathcal R} + O\!\left( \frac{\ln\mathcal R}{\mathcal R^2} \right),
\end{equation}
and using the stationarity property established in Sec.~\ref{subsec:EP_sequences}, the normalized Wronskian evaluated along the repelling-point branch can be written as
\begin{equation}
	F\!\left(\lambda_r(\mathcal R);\omega,r_0\right) = \frac{2\ii\omega} { 1+\rho e^{\ii\theta} \left[ 1+\dfrac{\chi}{\mathcal R} \right] } + O\!\left( \frac{\ln\mathcal R}{\mathcal R^2} \right),
	\label{eq:F_repelling_subleading_CAM}
\end{equation}
where
\begin{equation}
	\chi = \frac{2\ii(\lambda_\infty^2-1/4)} {\widehat{\omega}}.
	\label{eq:chi_CAM}
\end{equation}

Writing $\chi=u+\ii v$, the subleading factor changes the effective modulus and phase according to $\rho_{\rm eff} =\rho[1+u/\mathcal R]+O(\ln\mathcal R/\mathcal R^2)$ and $\theta_{\rm eff} =\theta+v/\mathcal R+O(\ln\mathcal R/\mathcal R^2)$. At a real-coupling exceptional point, the reality condition then gives $1+\rho_{\rm eff}\cos\theta_{\rm eff} =O(\ln\mathcal R/\mathcal R^2)$, so that
\begin{equation}
	\left|\epsilon_{\rm EP}^{(\pm)}(\mathcal R)\right| = \frac{2\omega} {\sqrt{\rho_{\rm eff}^2-1}} + O\!\left( \frac{\ln\mathcal R}{\mathcal R^2} \right).
\end{equation}
Expanding at large $\mathcal R$ gives
\begin{equation}
	\left|\epsilon_{\rm EP}^{(\pm)}(\mathcal R)\right| = \epsilon_\infty + \frac{b}{\mathcal R} + O\!\left( \frac{\ln\mathcal R}{\mathcal R^2} \right),
	\label{eq:epsilon_finite_distance_CAM}
\end{equation}
with
\begin{equation}
	b = - \frac{\epsilon_\infty\rho^2} {\rho^2-1} \Re\!\left[ \frac{2\ii(\lambda_\infty^2-1/4)} {\widehat{\omega}} \right] = \frac{2\epsilon_\infty\rho^2} {\widehat{\omega}(\rho^2-1)} \Im\!\left(\lambda_\infty^2\right).
	\label{eq:b_CAM}
\end{equation}

For the family labeled by $n$, this becomes
\begin{equation}
	b_n = \frac{ 2\epsilon_\infty^{(n)}\rho_n^2 }{ \widehat{\omega}(\rho_n^2-1) } \Im\!\left[ \left(\lambda_\infty^{(n)}\right)^2 \right].
	\label{eq:b_family_CAM}
\end{equation}
For accumulation points in the first quadrant of the CAM plane, $b_n>0$, so that the critical-coupling magnitude approaches its asymptotic limit from above. Thus the two opposite-sign EP subsequences share the same $1/\mathcal R$ correction to the magnitude of the critical coupling. Any difference between their asymptotic expansions can enter only at higher order.

The magnitude of the critical coupling therefore approaches a finite nonzero limiting value as the perturbation is moved to increasingly large radius. This behavior is qualitatively different from that found in the corresponding frequency-plane point-defect problem, where the exceptional-point couplings become exponentially small at large distance. In the CAM problem, the saturation follows from the unit modulus of the propagation factor $e^{\ii\widehat{\omega}\mathcal R}$ at fixed real frequency and the finite limiting reflection amplitude with $\rho>1$.

Equations~\eqref{eq:lambda_repelling_asymptotic}, \eqref{eq:EP_locations_CAM}, \eqref{eq:same_sign_spacing_CAM}, \eqref{eq:mean_spacing_CAM}, \eqref{eq:epsilon_saturation_CAM}, and \eqref{eq:b_family_CAM} provide a set of quantitative large-distance predictions that will be tested numerically in Sec.~\ref{sec:numerical_results}.

% ============================================================
\section{Numerical results}
\label{sec:numerical_results}
% ============================================================

We now turn to the numerical analysis of the repelling-point branches and exceptional-point sequences. The numerical strategy employed here adapts to the CAM spectral problem the high-precision framework developed for the Schwarzschild quasinormal-mode problem in Ref.~\cite{OuldElHadj:2026vym}. We briefly recall the essential steps of the construction and the algorithm used to locate the repelling points and exceptional points, before testing the large-distance predictions of Sec.~\ref{sec:asymptotics} against the numerical results.

% ------------------------------------------------------------
\subsection{Numerical methods}
\label{subsec:numerical_methods}
% ------------------------------------------------------------

For the numerical calculations, we set $2M=1$. For prescribed real $\omega$ and complex angular momentum $\lambda$, the homogeneous ingoing and upgoing solutions are constructed by numerically integrating the Regge--Wheeler equation \eqref{eq:RW_CAM}, rewritten in terms of the Schwarzschild radial coordinate $r$. The ingoing solution is initialized in the near-horizon region using a convergent Taylor expansion of the regular factor multiplying $e^{-\ii\omega r_*}$. The upgoing solution and its radial derivative are initialized at a finite outer radius from their outgoing asymptotic expansions, resummed by means of diagonal Pad\'e approximants. The integrations are performed using arbitrary-precision arithmetic and the stiffness-switching method. The outer initialization and matching radius is chosen according to the radial interval under consideration.

Asymptotic matching at the outer radius provides the scattering amplitudes $A_{\lambda-1/2}^{(-)}(\omega)$ and $A_{\lambda-1/2}^{(+)}(\omega)$. The former determines the Wronskian $W_{\lambda-1/2}(\omega)$. The two homogeneous solutions are also evaluated at the position $r_0$ of the localized perturbation. These quantities are combined to construct the normalized Wronskian $F(\lambda;\omega,r_0)$ defined in Eq.~\eqref{eq:F_CAM}. The first and second derivatives with respect to $\lambda$ are evaluated using centered finite differences.

For fixed $\omega$ and $r_0$, the repelling points are obtained by solving the stationary-point condition $F_\lambda(\lambda_r;\omega,r_0)=0$ of Eq.~\eqref{eq:repelling_CAM} using Newton's method in the complex-$\lambda$ plane. A first solution on a given branch is found from a suitable initial estimate. The branch is then followed by continuation in $r_0$, using the solution obtained at one perturbation location as the initial estimate at the next. This procedure allows a given repelling-point family to be tracked continuously over an extended radial interval.

Along each branch, we evaluate $F(\lambda_r;\omega,r_0)$ and monitor its imaginary part. Intervals over which $\Im F(\lambda_r;\omega,r_0)$ changes sign provide initial brackets for the locations at which the branch crosses the real $F$ axis. Each crossing is subsequently refined using a bracketed secant method with a bisection safeguard. At each radial iteration, the stationary-point condition \eqref{eq:repelling_CAM} is solved anew by Newton's method. Once the reality condition has converged, the exceptional-point location and critical coupling are identified as $\lambda_{\rm EP}=\lambda_r(r_{\rm EP})$ with $\epsilon_{\rm EP}=\Re F(\lambda_{\rm EP};\omega,r_{\rm EP})$.

As numerical consistency checks, we monitor the absolute residuals of the stationary-point and reality conditions, as well as the relative quantity $|\Im F|/|F|$. The second derivative $F_{\lambda\lambda}$ is also evaluated at the degeneracy to assess its second-order character.

All numerical calculations presented below were performed using \textit{Mathematica}.

% ------------------------------------------------------------
\subsection{Repelling-point branches}
\label{subsec:repelling_branches}
% ------------------------------------------------------------

\begin{figure}[htp]
	\centering
	\includegraphics[width=0.40\textwidth]{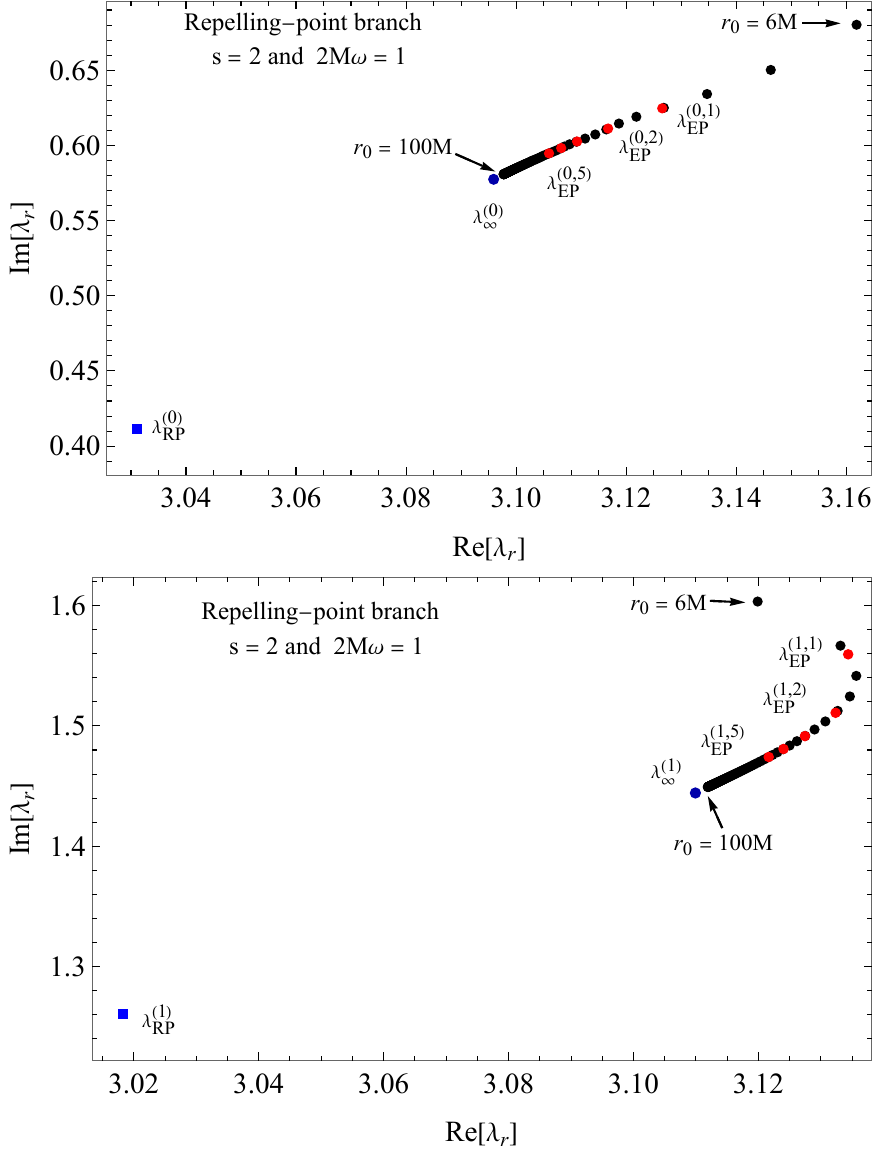}
	\caption{
		Repelling-point branches and exceptional points at $2M\omega=1$. The black points trace the repelling-point branches $F_\lambda(\lambda_r;\omega,r_0)=0$ for the $n=0$ (upper panel) and $n=1$ (lower panel) families as the perturbation location varies from $r_0=6M$ to $r_0=100M$. Red points denote the exceptional points satisfying the additional reality condition $\Im F=0$. Blue squares mark the unperturbed Schwarzschild Regge poles. The asymptotic accumulation points $\lambda_\infty^{(n)}$ are also indicated.
	}
	\label{fig:repelling_2Mw1}
\end{figure}

We first examine the repelling-point structure directly in the CAM plane. Figure~\ref{fig:repelling_2Mw1} shows the first two repelling-point families, $n=0$ and $n=1$, at the reduced frequency $\widehat{\omega}=1$. The repelling-point branches are traced as the position of the localized perturbation is varied, with the exceptional points and the unperturbed Schwarzschild Regge poles indicated for comparison.

Two features are immediately apparent. First, at fixed frequency, the exceptional points constitute discrete subsets of the continuous repelling-point branches in the CAM plane.

Second, as $r_0$ increases, the branches evolve toward distinct limiting points rather than toward the unperturbed Regge poles. This behavior is consistent with Eq.~\eqref{eq:R_stationary_CAM}, which identifies the accumulation points with stationary points of the analytically continued reflection amplitude.

\begin{figure}[htbp]
	\centering
	\includegraphics[width=0.40\textwidth]{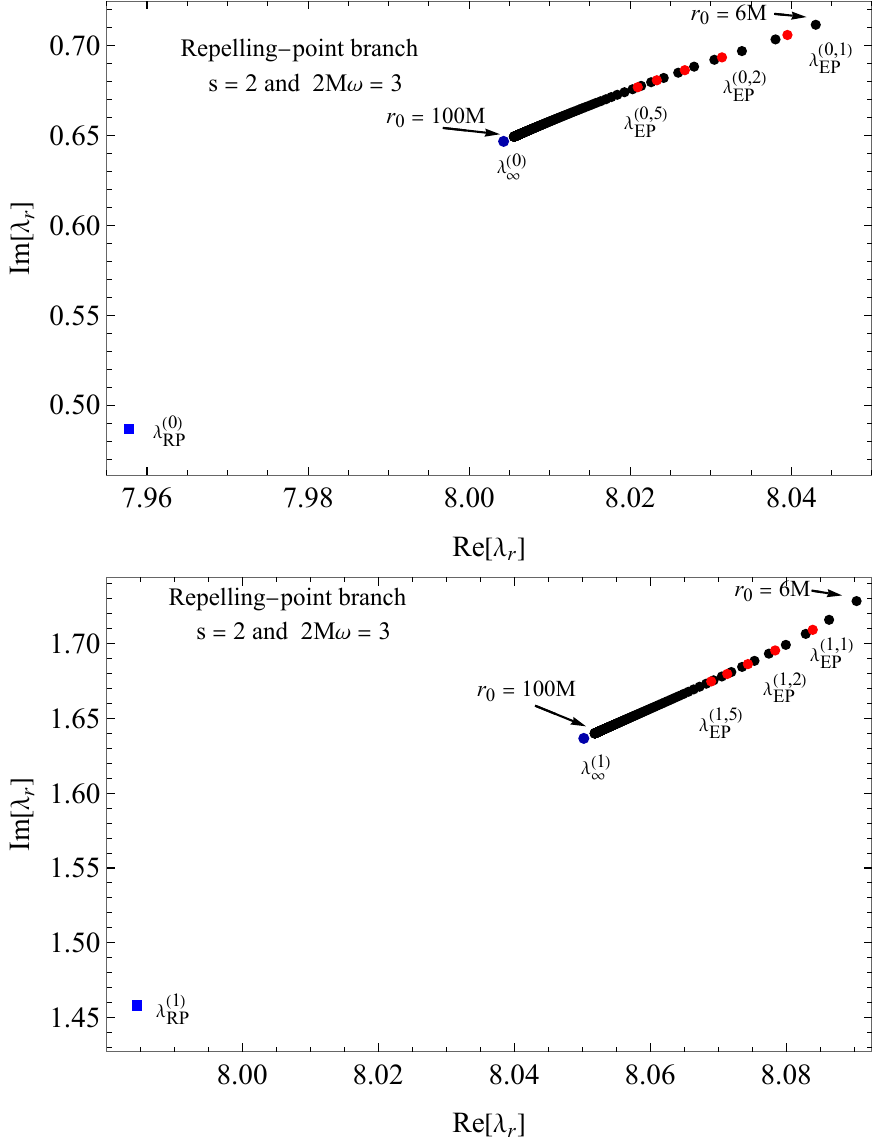}
	\caption{
		Repelling-point branches and exceptional points at $2M\omega=3$, with the same conventions as in Fig.~\ref{fig:repelling_2Mw1}. The upper and lower panels correspond to the $n=0$ and $n=1$ families, respectively.
	}
	\label{fig:repelling_2Mw3}
\end{figure}

The same organization persists at higher frequency. Figure~\ref{fig:repelling_2Mw3} shows the corresponding branches for $2M\omega=3$. Although the branches are shifted toward larger values of $\Re\lambda$, their qualitative organization remains unchanged.

The first five exceptional points of each family at $2M\omega=1$ and $2M\omega=3$ are collected in Table~\ref{tab:EPs}. The index $k$ used here labels the exceptional points of a given family in order of increasing perturbation radius, irrespective of the sign of the critical coupling. The table displays two characteristic features of the sequences: the alternating sign of the critical coupling and the gradual migration of $\lambda_{\rm EP}^{(n,k)}$ toward a limiting point within each family.

\begin{table}[htbp]
	\caption{
		First five exceptional points of the \(n=0\) and \(n=1\) families for \(2M\omega=1\) and \(2M\omega=3\), ordered by increasing perturbation radius \(r_{\rm EP}\).
	}
	\label{tab:EPs}
	\begin{ruledtabular}
		\footnotesize
		\setlength{\tabcolsep}{1pt}
		\begin{tabular}{cc c c r@{\,$\times$\,}l c}
			\(2M\omega\) &
			Family &
			\(k\) &
			\(r_{\rm EP}^{(n,k)}/M\) &
			\multicolumn{2}{c}{\(2M\epsilon_{\rm EP}^{(n,k)}\)} &
			\(\lambda_{\rm EP}^{(n,k)}\) \\
			\hline
			
			\(1\) & \(n=0\) & 1 & 9.045938
			& \(1.617044\) & \(10^{-1}\)
			& \(3.126581+0.624618\,\ii\) \\
			
			& & 2 & 11.84236
			& \(-1.406737\) & \(10^{-1}\)
			& \(3.116739+0.611164\,\ii\) \\
			
			& & 3 & 14.91050
			& \(1.261738\) & \(10^{-1}\)
			& \(3.111098+0.602557\,\ii\) \\
			
			& & 4 & 17.72407
			& \(-1.188212\) & \(10^{-1}\)
			& \(3.108212+0.598187\,\ii\) \\
			
			& & 5 & 20.78310
			& \(1.127027\) & \(10^{-1}\)
			& \(3.105998+0.594659\,\ii\) \\
			\hline
			
			& \(n=1\) & 1 & 7.249328
			& \(-3.786937\) & \(10^{-2}\)
			& \(3.134371+1.559484\,\ii\) \\
			
			& & 2 & 10.16081
			& \(1.685228\) & \(10^{-2}\)
			& \(3.132360+1.510903\,\ii\) \\
			
			& & 3 & 13.02717
			& \(-1.129690\) & \(10^{-2}\)
			& \(3.127451+1.491552\,\ii\) \\
			
			& & 4 & 15.93092
			& \(8.773779\) & \(10^{-3}\)
			& \(3.124021+1.480851\,\ii\) \\
			
			& & 5 & 18.83584
			& \(-7.391739\) & \(10^{-3}\)
			& \(3.121651+1.474180\,\ii\) \\
			\hline
			
			\(3\) & \(n=0\) & 1 & 6.338514
			& \(-2.362614\) & \(10^{-1}\)
			& \(8.039517+0.705930\,\ii\) \\
			
			& & 2 & 7.347167
			& \(2.064691\) & \(10^{-1}\)
			& \(8.031389+0.693464\,\ii\) \\
			
			& & 3 & 8.283839
			& \(-1.896260\) & \(10^{-1}\)
			& \(8.026776+0.686342\,\ii\) \\
			
			& & 4 & 9.260151
			& \(1.758833\) & \(10^{-1}\)
			& \(8.023302+0.680732\,\ii\) \\
			
			& & 5 & 10.19243
			& \(-1.665313\) & \(10^{-1}\)
			& \(8.020936+0.676877\,\ii\) \\
			\hline
			
			& \(n=1\) & 1 & 6.841471
			& \(-1.265292\) & \(10^{-2}\)
			& \(8.083910+1.709262\,\ii\) \\
			
			& & 2 & 7.804738
			& \(8.859884\) & \(10^{-3}\)
			& \(8.078386+1.695470\,\ii\) \\
			
			& & 3 & 8.756873
			& \(-6.816894\) & \(10^{-3}\)
			& \(8.074375+1.686341\,\ii\) \\
			
			& & 4 & 9.707386
			& \(5.554658\) & \(10^{-3}\)
			& \(8.071339+1.679744\,\ii\) \\
			
			& & 5 & 10.65617
			& \(-4.712310\) & \(10^{-3}\)
			& \(8.068975+1.674752\,\ii\) \\
		\end{tabular}
	\end{ruledtabular}
\end{table}

The higher-frequency sequences contain more exceptional points over a given radial interval, consistently with the inverse-frequency dependence of the mean asymptotic spacing predicted by Eq.~\eqref{eq:mean_spacing_CAM}.

% ------------------------------------------------------------
\subsection{Tests of the large-distance asymptotics}
\label{subsec:asymptotic_tests}
% ------------------------------------------------------------

We now test the large-distance predictions of Sec.~\ref{sec:asymptotics}. Four complementary diagnostics are considered: the spacing of the exceptional points, their radial positions, the critical perturbation strength, and their accumulation in the CAM plane. These quantities probe distinct aspects of the same asymptotic CAM structure.

The stationary-point data and the corresponding asymptotic parameters for the first two CAM families at $2M\omega=1$ are summarized in Table~\ref{tab:asymptotic_CAM_data}. The accumulation points $\lambda_\infty^{(n)}$ are obtained by solving Eq.~\eqref{eq:R_stationary_CAM} in the unperturbed Schwarzschild problem. The corresponding reflection amplitudes and their derivatives determine all the family-dependent quantities entering the large-distance predictions, without fitting the numerical EP sequences.

\begin{table}[htp]
	\caption{
		Asymptotic parameters of the first two CAM families at $2M\omega=1$, determined from the stationary points of the analytically continued reflection amplitude in the unperturbed Schwarzschild problem. The coefficients $a_n$ and $b_n$ governing the leading finite-distance corrections are obtained from Eqs.~\eqref{eq:a_CAM} and \eqref{eq:b_family_CAM}, respectively.
	}
	\label{tab:asymptotic_CAM_data}
	\centering
	\begin{tabular}{lcc}
		\hline\hline
		Quantity & $n=0$ & $n=1$
		\\
		\hline
		
		$\lambda_\infty^{(n)}$
		&
		$3.095932+0.577416\,\ii$
		&
		$3.109912+1.444289\,\ii$
		\\
		
		$\mathfrak R_\infty^{(n)}$
		&
		$19.70606+14.29188\,\ii$
		&
		$651.51360-232.06826\,\ii$
		\\
		
		$\rho_n$
		&
		$24.34310$
		&
		$691.61091$
		\\
		
		$\delta_n$
		&
		$0.627474$
		&
		$-0.342186$
		\\
		
		$2M\epsilon_\infty^{(n)}$
		&
		$8.22282\times10^{-2}$
		&
		$2.89180\times10^{-3}$
		\\
		
		$a_n$
		&
		$0.174162+0.328270\,\ii$
		&
		$0.192132+0.485562\,\ii$
		\\
		
		$|a_n|$
		&
		$0.371610$
		&
		$0.522193$
		\\
		
		$2Mb_n$
		&
		$0.588972$
		&
		$0.0519555$
		\\
		
		\hline\hline
	\end{tabular}
\end{table}

% ------------------------------------------------------------
\subsubsection{Exceptional-point spacing}
\label{subsubsec:EP_spacing}
% ------------------------------------------------------------

The interlacing of the positive- and negative-coupling subsequences gives rise to two alternating asymptotic spacings, as predicted by Eqs.~\eqref{eq:spacing_plus_minus_CAM} and \eqref{eq:spacing_minus_plus_CAM}. Their arithmetic mean tends to $\pi/\widehat{\omega}$, whereas successive exceptional points belonging to the same coupling-sign subsequence are separated asymptotically by $2\pi/\widehat{\omega}$.

\begin{figure*}[htp]
	\centering
	\includegraphics[width=0.88\textwidth]{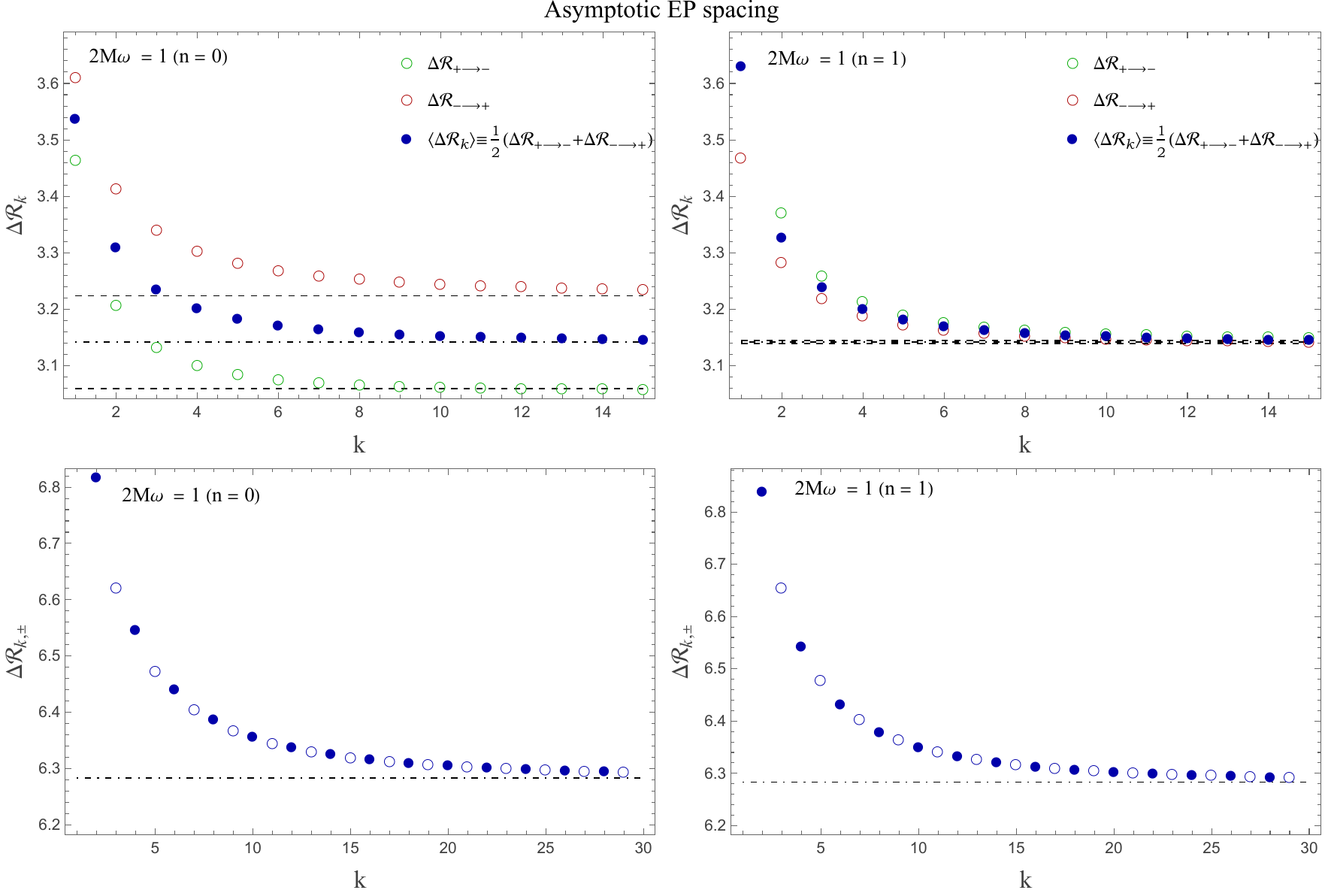}
	\caption{
		Asymptotic spacing of the exceptional points at $2M\omega=1$. Upper panels: consecutive EP spacings for the $n=0$ (left) and $n=1$ (right) families. Open symbols denote the two alternating spacings, while filled symbols show their local mean. The horizontal dashed lines indicate the family-dependent limiting spacings $2\alpha_n/\widehat{\omega}$ and $2(\pi-\alpha_n)/\widehat{\omega}$, while the dot-dashed line marks their arithmetic mean $\pi/\widehat{\omega}$. Lower panels: spacings between successive EPs belonging to the positive-coupling (filled circles) and negative-coupling (open circles) subsequences. The horizontal dot-dashed line marks their common asymptotic value $2\pi/\widehat{\omega}$.
	}
	\label{fig:EPspacing}
\end{figure*}

Figure~\ref{fig:EPspacing} tests these predictions for the first two families at $2M\omega=1$. All spacings are measured in the dimensionless tortoise coordinate $\mathcal R$. The upper panels display the two alternating spacings together with their local mean. The lower panels show the spacings obtained after separating the exceptional points according to the sign of their critical coupling.

The numerical sequences approach their respective theoretical limits, providing quantitative support for the asymptotic predictions of Sec.~\ref{subsec:EP_sequences}. The distinction between the two limiting spacings is clearly resolved for the $n=0$ family, whereas it is much less pronounced for the $n=1$ family. This difference follows directly from the values of $\rho_n$ reported in Table~\ref{tab:asymptotic_CAM_data}: the large value of $\rho_1$ makes $\alpha_1$ close to $\pi/2$, resulting in two nearly equal asymptotic spacings.

% ------------------------------------------------------------
\subsubsection{EP locations}
\label{subsubsec:EP_locations}
% ------------------------------------------------------------

A more restrictive test is provided by the locations of the exceptional points themselves. According to Eq.~\eqref{eq:EP_locations_CAM}, the two coupling-sign subsequences are asymptotically linear when indexed separately. They share the same slope $2\pi/\widehat{\omega}$, while their offsets are governed by the family-dependent combinations $\pm\alpha_n-\delta_n$, up to the choice of the index origin and of the additive constant in the tortoise coordinate.

\begin{figure}[htp]
	\centering
	\includegraphics[width=0.40\textwidth]
	{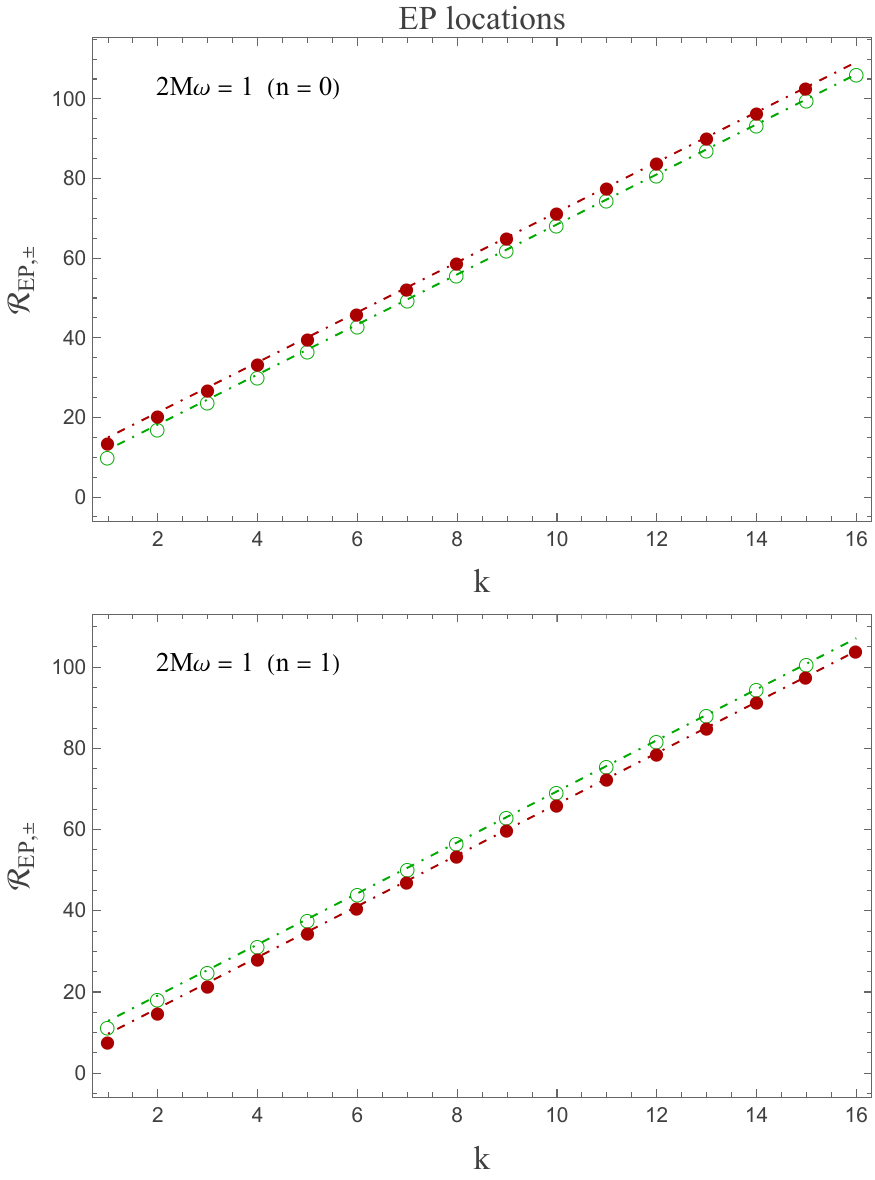}
	\caption{
		Asymptotic locations of the exceptional points at $2M\omega=1$ for the $n=0$ (upper panel) and $n=1$ (lower panel) families. Open and filled circles denote the positive- and negative-coupling subsequences, respectively, indexed separately. The green and red dot-dashed lines represent the corresponding leading-order predictions of Eq.~\eqref{eq:EP_locations_CAM}, with a common slope $2\pi/\widehat{\omega}$ and offsets determined from the stationary-point data.
	}
	\label{fig:EPlocations}
\end{figure}

Figure~\ref{fig:EPlocations} compares the numerical locations with the leading-order asymptotic predictions obtained from the stationary-point data in Table~\ref{tab:asymptotic_CAM_data}. Once the coordinate and indexing conventions are fixed, both the slopes and the offsets of the theoretical lines are determined by Eq.~\eqref{eq:EP_locations_CAM}, without fitting the numerical EP sequences.

The numerical sequences exhibit good agreement with their respective theoretical predictions. The residual deviations from the leading-order predictions decrease with increasing $k$ and are consistent with the $O(k^{-1})$ remainder in Eq.~\eqref{eq:EP_locations_CAM}. The agreement in both slopes and offsets therefore provides quantitative support for the phase-dependent radial organization derived in Sec.~\ref{subsec:EP_sequences}.

% ------------------------------------------------------------
\subsubsection{Critical-coupling saturation}
\label{subsubsec:critical_saturation}
% ------------------------------------------------------------

The third diagnostic concerns the strength of the localized perturbation required to produce the degeneracy. According to Eq.~\eqref{eq:epsilon_saturation_CAM}, the two coupling-sign subsequences approach a common finite nonzero magnitude $\epsilon_\infty^{(n)}$, with a leading finite-distance correction proportional to $1/\mathcal R$.

\begin{figure}[htp]
	\centering
	\includegraphics[width=0.40\textwidth]
	{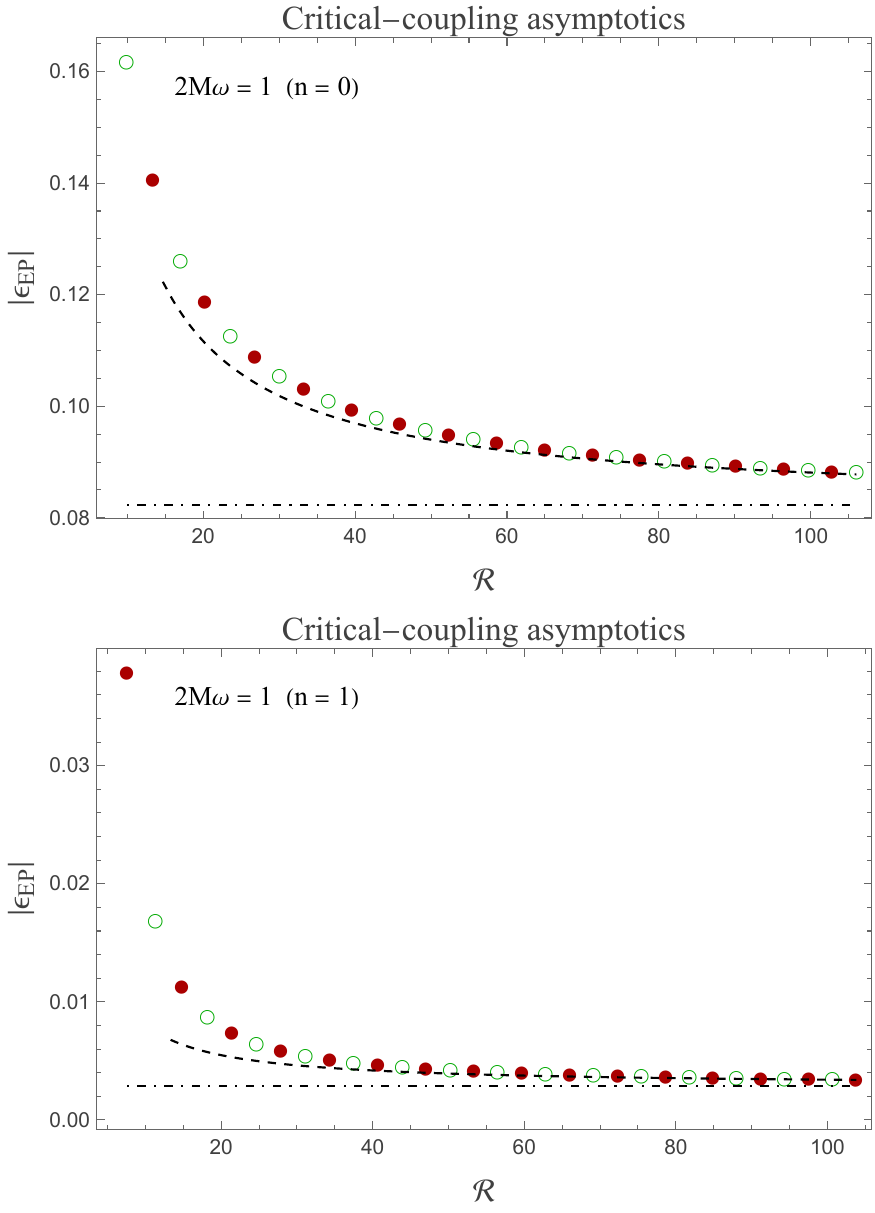}
	\caption{
		Critical-coupling asymptotics at $2M\omega=1$ for the $n=0$ (upper panel) and $n=1$ (lower panel) families. Open green and filled red circles denote the positive- and negative-coupling subsequences, respectively. The horizontal dot-dashed lines indicate the limiting magnitudes $\epsilon_\infty^{(n)}$ predicted by Eq.~\eqref{eq:epsilon_infinity_family_CAM}. The dashed curves represent the leading finite-distance predictions $\epsilon_\infty^{(n)}+b_n/\mathcal R$ of Eq.~\eqref{eq:epsilon_saturation_CAM}, with $b_n$ given by Eq.~\eqref{eq:b_family_CAM}.
	}
	\label{fig:EPcritical}
\end{figure}

Figure~\ref{fig:EPcritical} compares the numerical critical couplings with the asymptotic predictions obtained from the stationary-point data in Table~\ref{tab:asymptotic_CAM_data}. Both the limiting magnitude $\epsilon_\infty^{(n)}$ and the correction coefficient $b_n$ are determined from the unperturbed Schwarzschild problem through Eqs.~\eqref{eq:epsilon_infinity_family_CAM} and \eqref{eq:b_family_CAM}, respectively, without fitting the numerical EP sequences.

For both families, the positive- and negative-coupling subsequences approach the same nonzero limiting magnitude from above, in agreement with Eq.~\eqref{eq:epsilon_saturation_CAM} and the positive values of $b_n$ reported in Table~\ref{tab:asymptotic_CAM_data}. More stringently, the inclusion of the leading $1/\mathcal R$ correction, whose coefficient is predicted by Eq.~\eqref{eq:b_family_CAM}, improves the agreement with the numerical data for both subsequences. The residual deviations decrease with increasing $\mathcal R$ and remain bounded after rescaling by $\mathcal R^2/\ln\mathcal R$ over the numerical range considered, consistently with the $O(\ln\mathcal R/\mathcal R^2)$ remainder in Eq.~\eqref{eq:epsilon_saturation_CAM}.

% ------------------------------------------------------------
\subsubsection{Accumulation in the CAM plane}
\label{subsubsec:CAM_accumulation}
% ------------------------------------------------------------

The final diagnostic concerns the accumulation of the exceptional points toward the stationary points $\lambda_\infty^{(n)}$. Equation~\eqref{eq:lambda_EP_accumulation_test} predicts that the rescaled complex displacement approaches the coefficient $a_n$, determined by Eq.~\eqref{eq:a_CAM}. In modulus, this yields $\mathcal R|\lambda_{\rm EP}^{(n)} -\lambda_\infty^{(n)}|\rightarrow|a_n|$.

\begin{figure}[htp]
	\centering
	\includegraphics[width=0.40\textwidth]
	{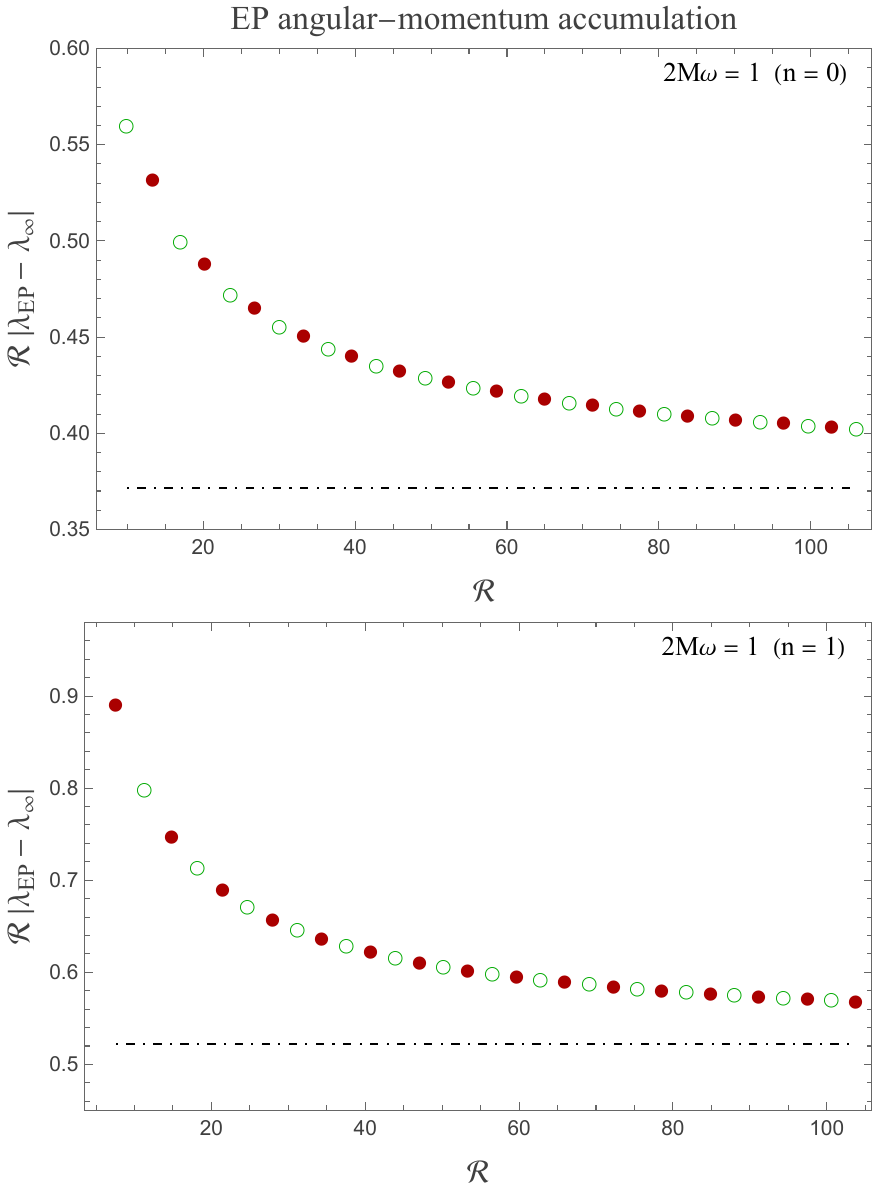}
	\caption{
		Angular-momentum accumulation of the exceptional points at $2M\omega=1$ for the $n=0$ (upper panel) and $n=1$ (lower panel) families. The rescaled distance $\mathcal R|\lambda_{\rm EP}^{(n)} -\lambda_\infty^{(n)}|$ tests the accumulation law predicted by Eq.~\eqref{eq:lambda_EP_accumulation_test}. Open green and filled red circles denote the positive- and negative-coupling subsequences, respectively. The horizontal dot-dashed lines indicate the theoretical limiting values $|a_n|$, with $a_n$ given by Eq.~\eqref{eq:a_CAM}.
	}
	\label{fig:EPaccumulation}
\end{figure}

Figure~\ref{fig:EPaccumulation} compares this quantity with the theoretical values of $|a_n|$ reported in Table~\ref{tab:asymptotic_CAM_data}. Both the accumulation points $\lambda_\infty^{(n)}$ and the coefficients $a_n$ are determined from the unperturbed Schwarzschild problem through Eqs.~\eqref{eq:R_stationary_CAM} and \eqref{eq:a_CAM}, respectively, without fitting the numerical EP sequences.

For both families, the two coupling-sign subsequences approach the same theoretical limiting magnitude $|a_n|$ from above, in agreement with Eq.~\eqref{eq:lambda_EP_accumulation_test}. A more stringent numerical test is provided by the complex residual $\mathcal R(\lambda_{\rm EP}^{(n)} -\lambda_\infty^{(n)})-a_n$, whose modulus decreases with increasing $\mathcal R$ for all four subsequences. After rescaling by $\mathcal R/\ln\mathcal R$, the residual magnitudes exhibit a weak dependence on $\mathcal R$ at large distances and remain of order unity over the numerical range considered. This behavior is consistent with the asymptotic remainder in Eq.~\eqref{eq:lambda_EP_accumulation_test} and supports the common complex accumulation coefficient $a_n$ predicted by Eq.~\eqref{eq:a_CAM} for both coupling-sign subsequences of each family.

Taken together, these complementary numerical diagnostics support the large-distance picture derived in Sec.~\ref{sec:asymptotics}. The repelling points accumulate on stationary points of the analytically continued reflection amplitude $\mathfrak R_{\lambda-1/2}$ rather than on the Schwarzschild Regge poles, as predicted by Eq.~\eqref{eq:R_stationary_CAM}. The exceptional points form two interlaced subsequences with the radial organization predicted by Eq.~\eqref{eq:EP_locations_CAM}. Their critical couplings approach finite nonzero magnitudes according to Eq.~\eqref{eq:epsilon_saturation_CAM}, while their accumulation in the CAM plane is governed by the common leading $1/\mathcal R$ correction predicted by Eq.~\eqref{eq:lambda_EP_accumulation_test}.

% ============================================================
\section{Local spectral geometry and monodromy}
\label{sec:local_topology}
% ============================================================

We now examine the local spectral geometry of the two Regge-pole branches that coalesce at an exceptional point. The square-root normal form derived in Sec.~\ref{subsec:CAM_local_structure} shows that variations of the coupling $\epsilon$ at fixed perturbation position $r_0$ and variations of $r_0$ at fixed $\epsilon$ define two real cuts through the same two-sheeted spectral surface. We first investigate these local unfoldings numerically and then probe the associated branch-point topology by encircling the exceptional point in the real parameter plane $(\epsilon,r_0)$, thereby testing the monodromy of the two spectral branches.

% ------------------------------------------------------------
\subsection{Hyperbolic unfolding of the exceptional point}
\label{subsec:hyperbolic_unfolding}
% ------------------------------------------------------------

The hyperbolic geometry associated with second-order exceptional points has been investigated in detail in the Schwarzschild QNM spectrum in Ref.~\cite{OuldElHadj:2026vym}. Here, we examine its manifestation in the complex angular momentum plane and test quantitatively the square-root normal form given by Eq.~\eqref{eq:sqrt_CAM}.

For the exceptional point considered here, both $F_{\lambda\lambda}^{\rm EP}\neq0$ and $\Im F_{r_0}^{\rm EP}\neq0$ are numerically satisfied. The latter condition ensures that variations of the two real parameters $\epsilon$ and $r_0$ provide a nondegenerate local unfolding of the branch point.

We first vary the perturbation strength $\epsilon$ while keeping the position of the perturbation fixed at $r_0=r_{\rm EP}+\delta r_0$. The two Regge-pole branches are followed continuously in the complex-$\lambda$ plane in the neighborhood of $\epsilon_{\rm EP}$.

The origin of the hyperbolic structure follows directly from Eq.~\eqref{eq:sqrt_CAM}. Introducing the local complex coordinate
\begin{equation}
	z= \left(\frac{F_{\lambda\lambda}^{\rm EP}}{2}\right)^{1/2} (\lambda-\lambda_{\rm EP}) =X+\ii Y,
	\label{eq:hyperbolic_coordinate_CAM}
\end{equation}
the leading-order spectral equation gives
\begin{equation}
	\begin{aligned}
		X^2-Y^2 &=\delta\epsilon -\Re F_{r_0}^{\rm EP}\delta r_0,\\ 2XY &=-\Im F_{r_0}^{\rm EP}\delta r_0.
	\end{aligned}
	\label{eq:hyperbolic_geometry_CAM}
\end{equation}
At fixed nonzero $\delta r_0$, the second relation defines a rectangular hyperbola. On the exceptional cut $\delta r_0=0$, the hyperbola degenerates into two orthogonal crossing directions. Reversing the sign of $\delta r_0$ exchanges the quadrants occupied by the hyperbolic branches.

\begin{figure}[htp]
	\centering
	\includegraphics[width=0.90\columnwidth]
	{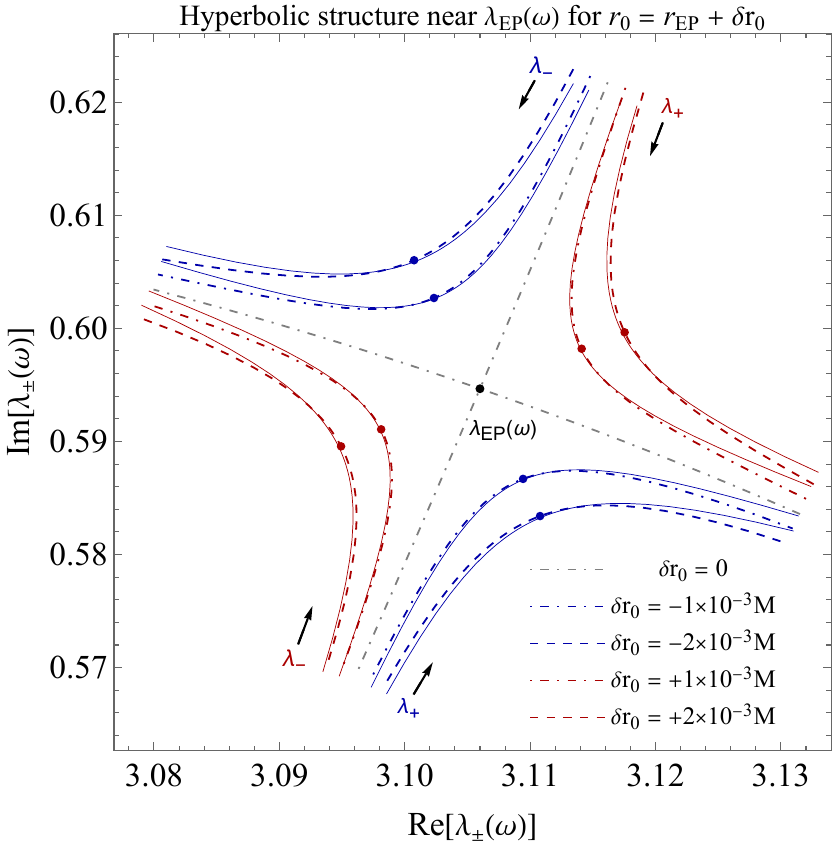}
	\caption{
		Hyperbolic spectral structure under coupling variation near an exceptional point. The two Regge-pole branches are followed as the real coupling $\epsilon$ is varied for several fixed perturbation locations $r_0=r_{\rm EP}+\delta r_0$. The exceptional cut $\delta r_0=0$ passes through $\lambda_{\rm EP}$, where the two simple Regge poles coalesce. Nonzero radial detunings lift the degeneracy and generate avoided-crossing trajectories, as predicted by Eqs.~\eqref{eq:sqrt_CAM} and \eqref{eq:hyperbolic_geometry_CAM}. Changing the sign of $\delta r_0$ exchanges the complementary hyperbolic configurations.
	}
	\label{fig:hyperbolic_var_eps}
\end{figure}

Figure~\ref{fig:hyperbolic_var_eps} illustrates this behavior for several values of $\delta r_0$ on both sides of the exceptional location. The numerical trajectories exhibit the crossing and avoided-crossing structures predicted by Eqs.~\eqref{eq:sqrt_CAM} and \eqref{eq:hyperbolic_geometry_CAM}.

On the exceptional cut $\delta r_0=0$, Eq.~\eqref{eq:sqrt_CAM} predicts the characteristic square-root splitting
\begin{equation}
	|\lambda_+-\lambda_-| \simeq 2\left| \frac{2}{F_{\lambda\lambda}^{\rm EP}} \right|^{1/2} |\delta\epsilon|^{1/2}.
	\label{eq:numerical_sqrt_eps}
\end{equation}
A logarithmic fit of the numerical pole separation to a power law yields the exponent $p_\epsilon\simeq0.50019$, in excellent agreement with the theoretical value $1/2$. Furthermore, the numerical separation agrees with the analytical prediction in Eq.~\eqref{eq:numerical_sqrt_eps}, including its prefactor, without fitting the latter to the numerical trajectories.

A complementary cut is obtained by fixing $\epsilon=\epsilon_{\rm EP}+\delta\epsilon$ and varying the perturbation position $r_0$. The exceptional point is crossed when $\delta\epsilon=0$, whereas a nonzero coupling detuning moves the parameter path away from the degeneracy. The corresponding hyperbolic geometry follows from Eq.~\eqref{eq:hyperbolic_geometry_CAM} by eliminating $\delta r_0$ rather than $\delta\epsilon$.

\begin{figure}[htp]
	\centering
	\includegraphics[width=0.90\columnwidth]
	{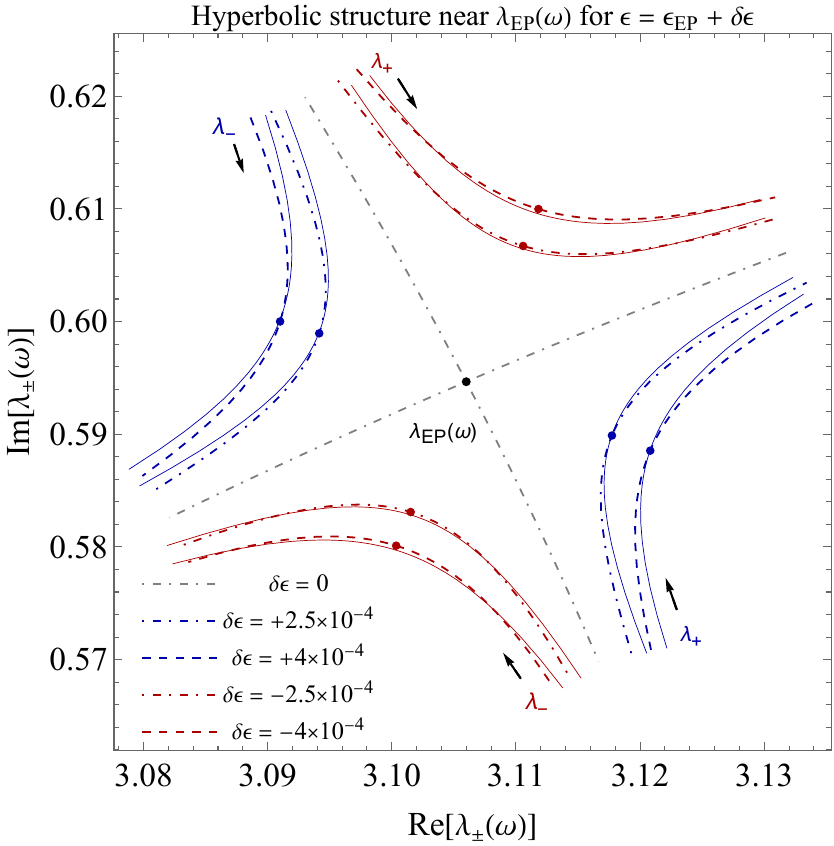}
	\caption{
		Hyperbolic spectral structure under perturbation-location variation near an exceptional point. The two Regge-pole branches are followed as $r_0$ is varied for several fixed couplings $\epsilon=\epsilon_{\rm EP}+\delta\epsilon$. The exceptional cut $\delta\epsilon=0$ passes through $\lambda_{\rm EP}$. Nonzero coupling detunings lift the degeneracy and generate complementary avoided-crossing trajectories, as predicted by Eqs.~\eqref{eq:sqrt_CAM} and \eqref{eq:hyperbolic_geometry_CAM}. Reversing the sign of $\delta\epsilon$ exchanges the complementary hyperbolic configurations.
	}
	\label{fig:hyperbolic_var_r0}
\end{figure}

Figure~\ref{fig:hyperbolic_var_r0} shows the corresponding trajectories. As in the previous case, the two Regge poles coalesce only on the exceptional cut. Nonzero coupling detunings generate complementary avoided-crossing structures, whose local configurations are exchanged upon reversing the sign of $\delta\epsilon$, in agreement with Eq.~\eqref{eq:sqrt_CAM}.

For $\epsilon=\epsilon_{\rm EP}$,
Eq.~\eqref{eq:sqrt_CAM} similarly gives
\begin{equation}
	|\lambda_+-\lambda_-| \simeq 2\left| \frac{2F_{r_0}^{\rm EP}} {F_{\lambda\lambda}^{\rm EP}} \right|^{1/2} |\delta r_0|^{1/2}.
	\label{eq:numerical_sqrt_r0}
\end{equation}
The corresponding logarithmic fit yields $p_{r_0}\simeq0.49982$, again in excellent agreement with the theoretical exponent $1/2$. The numerical pole separation also agrees with the analytical prefactor in Eq.~\eqref{eq:numerical_sqrt_r0}.

For both parameter variations, the ratios of the numerical separations to the predictions of Eqs.~\eqref{eq:numerical_sqrt_eps} and \eqref{eq:numerical_sqrt_r0} remain close to unity over a broad range of detunings. Deviations become more pronounced at the smallest detunings, where the numerical determination of the coalescing poles becomes particularly sensitive to the accuracy of the reference exceptional point.

The two numerical unfoldings therefore represent complementary real cuts through the same local spectral surface. Despite the fundamentally different large-distance organization of exceptional points in the QNM and Regge-pole spectra, discussed in Sec.~\ref{sec:asymptotics} and Ref.~\cite{OuldElHadj:2026vym}, their local spectral geometry exhibits the same universal square-root structure.

% -----------------------------------------------------------
\subsection{Encircling the exceptional point}
\label{subsec:EP_encircling}
% ------------------------------------------------------------

The two-sheeted structure implied by Eq.~\eqref{eq:sqrt_CAM} can be probed more directly by following the Regge-pole branches along a closed contour in the real parameter plane $(\epsilon,r_0)$. We consider a loop surrounding the exceptional point $(\epsilon_{\rm EP},r_{\rm EP})$, parametrized by
\begin{equation}
	\delta\epsilon(\theta)=\rho_\epsilon\cos\theta, \qquad \delta r_0(\theta)=\rho_r\sin\theta, \qquad 0\leq\theta\leq2\pi,
	\label{eq:real_EP_loop}
\end{equation}
where $\delta\epsilon=\epsilon-\epsilon_{\rm EP}$ and $\delta r_0=r_0-r_{\rm EP}$.

In terms of the local square-root argument,
\begin{equation}
	\zeta=\delta\epsilon-F_{r_0}^{\rm EP}\delta r_0,
	\label{eq:zeta_CAM}
\end{equation}
the normal form \eqref{eq:sqrt_CAM} takes the form
\begin{equation}
	\lambda_\pm-\lambda_{\rm EP} \simeq \pm \left( \frac{2\zeta}{F_{\lambda\lambda}^{\rm EP}} \right)^{1/2}.
	\label{eq:lambda_zeta_CAM}
\end{equation}
Under the real loop \eqref{eq:real_EP_loop}, the image of the contour in the complex $\zeta$ plane is
\begin{equation}
	\zeta(\theta) = \rho_\epsilon\cos\theta - F_{r_0}^{\rm EP}\rho_r\sin\theta.
	\label{eq:zeta_loop_CAM}
\end{equation}
Because $F_{r_0}^{\rm EP}$ is complex and $\Im F_{r_0}^{\rm EP}\neq0$ for the exceptional point considered here, this image is a nondegenerate closed curve in the $\zeta$ plane. For a contour enclosing $(\epsilon_{\rm EP},r_{\rm EP})$, it winds once around $\zeta=0$. Analytic continuation around the loop therefore changes the sign of the square root in Eq.~\eqref{eq:lambda_zeta_CAM}.

As a result, the two Regge-pole branches are exchanged after one complete circuit,
\begin{equation}
	\lambda_+(2\pi)=\lambda_-(0), \qquad \lambda_-(2\pi)=\lambda_+(0),
	\label{eq:EP_sheet_exchange}
\end{equation}
which is the characteristic monodromy of a second-order exceptional point. A second circuit restores the initial labeling of the branches,
\begin{equation}
	\lambda_\pm(4\pi)=\lambda_\pm(0).
	\label{eq:EP_double_loop}
\end{equation}

This behavior is the CAM counterpart of the sheet exchange observed previously for Schwarzschild QNMs in Ref.~\cite{OuldElHadj:2026vym}, and provides a direct topological test of the branch-point structure in the present spectral problem.

\begin{figure*}[htp]
	\centering
	\includegraphics[width=\textwidth]
	{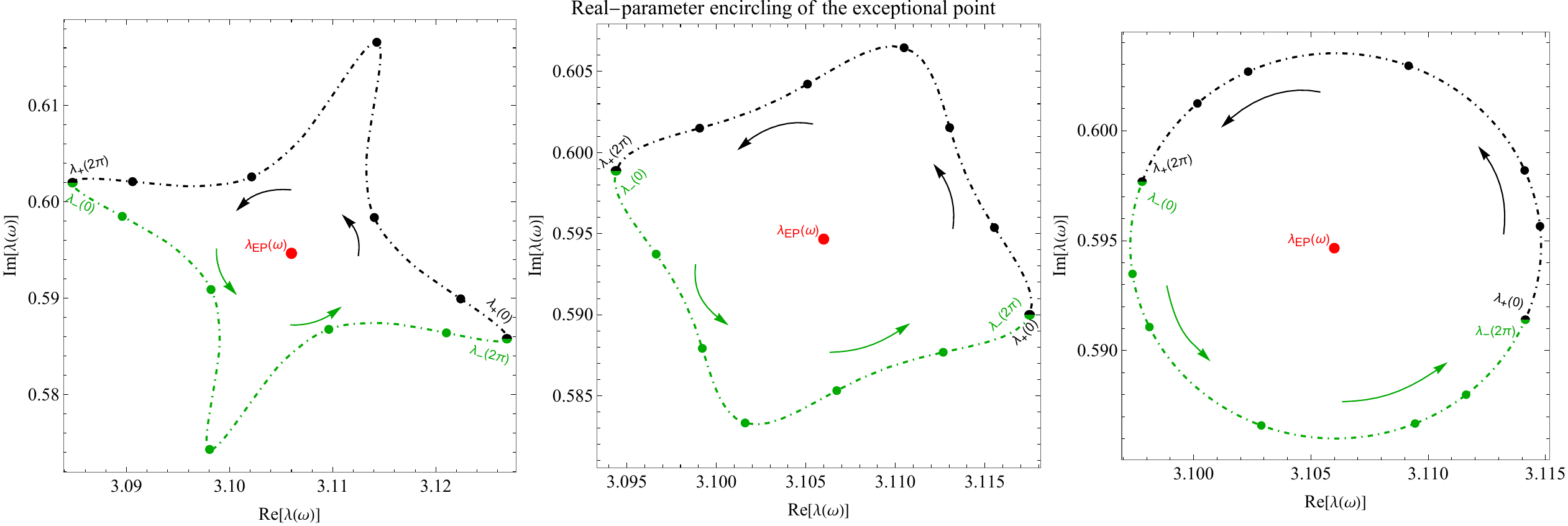}
	\caption{
		Real-parameter encircling of the exceptional point. The two Regge-pole branches are continuously followed along closed loops in the real $(\epsilon,r_0)$ parameter plane surrounding $(\epsilon_{\rm EP},r_{\rm EP})$, as defined by Eq.~\eqref{eq:real_EP_loop}. According to the local normal form \eqref{eq:lambda_zeta_CAM}, the corresponding image in the $\zeta$ plane winds once around the branch point at $\zeta=0$, producing the sheet exchange predicted by Eq.~\eqref{eq:EP_sheet_exchange}. After one complete circuit, the two endpoints are exchanged, $\lambda_+(2\pi)=\lambda_-(0)$ and $\lambda_-(2\pi)=\lambda_+(0)$. The panels illustrate the same monodromy for progressively more local encircling contours. Arrows indicate the direction of continuation.
	}
	\label{fig:real_EP_encircling}
\end{figure*}

Figure~\ref{fig:real_EP_encircling} shows this permutation explicitly. The two Regge poles are followed continuously along the closed real parameter loop \eqref{eq:real_EP_loop}, and each branch terminates after one circuit at the initial position of the other. The same exchange is observed for progressively smaller loops, confirming that it is a local topological feature of the exceptional point rather than an artifact of a particular large contour.

\subsection{Two-sheeted spectral surface}
\label{subsec:Riemann_surface_EP}
% ------------------------------------------------------------

The spectral permutation established in Eqs.~\eqref{eq:EP_sheet_exchange} and \eqref{eq:EP_double_loop} admits a direct geometrical interpretation in terms of the local spectral surface associated with the exceptional point.

Writing the complex unfolding variable introduced in Eq.~\eqref{eq:zeta_CAM} as $\zeta=\rho e^{\ii\varphi}$, the local branches in Eq.~\eqref{eq:lambda_zeta_CAM} take the form
\begin{equation}
	\lambda_\pm-\lambda_{\rm EP} \simeq \pm \left( \frac{2\rho}{F_{\lambda\lambda}^{\rm EP}} \right)^{1/2} e^{\ii\varphi/2}.
	\label{eq:Riemann_surface_CAM}
\end{equation}
Here, $\varphi$ denotes the argument of $\zeta$, rather than the angular parameter $\theta$ of the real contour defined in Eq.~\eqref{eq:real_EP_loop}.

Equation~\eqref{eq:Riemann_surface_CAM} describes a two-sheeted local spectral surface with a second-order branch point at $\zeta=0$. A continuous increase of $\varphi$ by $2\pi$ transports each branch onto the opposite sheet, whereas an increase of $4\pi$ restores the initial sheet, in accordance with Eqs.~\eqref{eq:EP_sheet_exchange} and \eqref{eq:EP_double_loop}.

\begin{figure*}[htp]
	\centering
	\includegraphics[width=\textwidth]
	{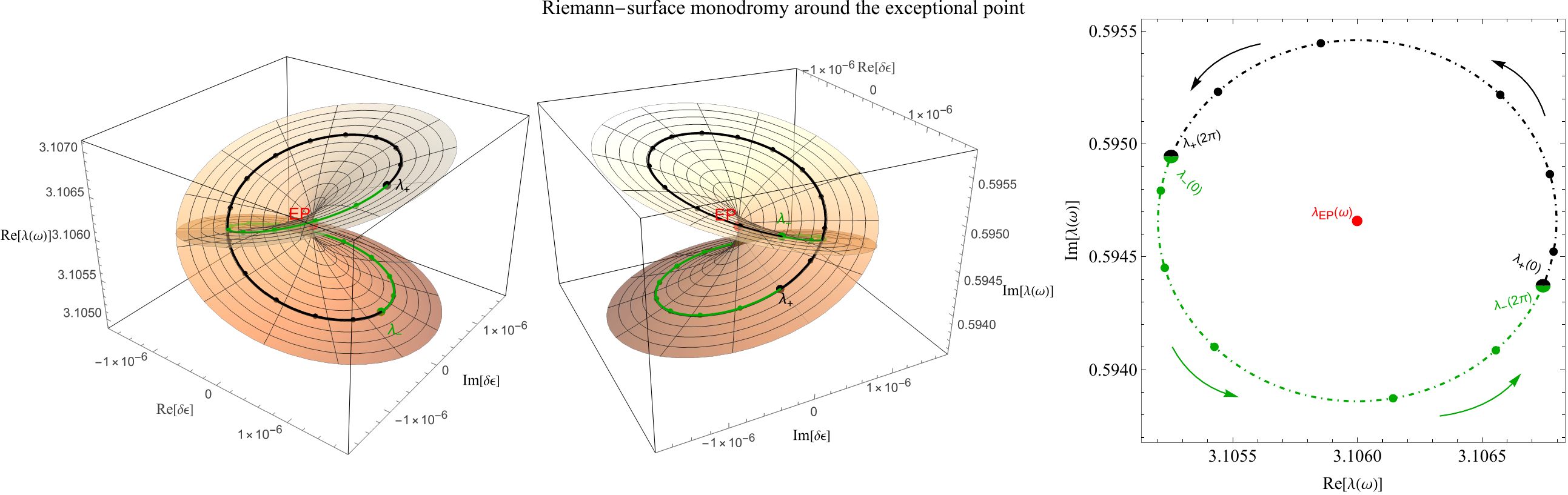}
\caption{
	Riemann-surface monodromy around the exceptional point. The two three-dimensional surfaces represent the real and imaginary parts of the local square-root approximation given by Eq.~\eqref{eq:Riemann_surface_CAM}. The black and green curves are obtained by numerical continuation of the Regge poles along the first and second circuits, respectively, in the complex coupling plane at fixed $r_0=r_{\rm EP}$. The right panel shows the corresponding projection onto the complex-$\lambda$ plane. A single circuit exchanges the two spectral branches, as predicted by Eq.~\eqref{eq:EP_sheet_exchange}, whereas two circuits restore the original branch according to Eq.~\eqref{eq:EP_double_loop}.
}
	\label{fig:Riemann_EP_monodromy}
\end{figure*}

Figure~\ref{fig:Riemann_EP_monodromy} compares the local spectral surface predicted by Eq.~\eqref{eq:Riemann_surface_CAM} with the trajectories obtained by numerical continuation of the Regge poles in the complex coupling plane at fixed $r_0=r_{\rm EP}$. The numerical trajectories closely follow the analytical surfaces, providing direct numerical support for the local square-root description and the associated spectral monodromy.

The hyperbolic unfoldings and the spectral monodromy are therefore complementary manifestations of the same local analytic structure. The former correspond to real cuts through the two-sheeted spectral surface, as described by Eq.~\eqref{eq:hyperbolic_geometry_CAM}, whereas the latter probes its branch-point topology directly. This local structure is universal for nondegenerate second-order exceptional points and is shared by the QNM spectrum investigated in Ref.~\cite{OuldElHadj:2026vym}. The distinctive features of the CAM problem arise instead from the global spectral connectivity and the large-distance organization of these degeneracies.

% ============================================================
\section{Exceptional Regge trajectories and global spectral structure}
\label{sec:global_structure}
% ============================================================

The analysis so far has been carried out primarily at fixed real frequency. We now investigate the global organization of the exceptional structure in the CAM spectrum from two complementary perspectives. First, we examine how the exceptional points themselves evolve as the real frequency $\omega$ is varied, thereby generating exceptional Regge trajectories. Second, we investigate the global spectral connectivity by continuing the coalescing Regge-pole branches to the unperturbed limit $\epsilon=0$ and identifying their Schwarzschild endpoints. These two aspects extend the analysis beyond the local two-sheeted geometry established in Sec.~\ref{sec:local_topology}.

% ------------------------------------------------------------
\subsection{Exceptional Regge trajectories}
\label{subsec:exceptional_Regge_trajectories}
% ------------------------------------------------------------

An ordinary Regge trajectory follows a simple pole $\lambda_n(\omega)$ of the Schwarzschild scattering matrix as the real frequency is varied. An exceptional Regge trajectory instead follows a second-order exceptional point of the perturbed CAM spectrum. At each frequency, $\lambda_{\rm EP}$ and $r_{\rm EP}$ satisfy the stationary-point and reality conditions of Eqs.~\eqref{eq:repelling_CAM} and \eqref{eq:EP_reality_CAM}, while the corresponding critical coupling is $\epsilon_{\rm EP} =\Re F(\lambda_{\rm EP};\omega,r_{\rm EP})$. An exceptional Regge trajectory is therefore characterized by the three frequency-dependent quantities $\lambda_{\rm EP}(\omega)$, $r_{\rm EP}(\omega)$, and $\epsilon_{\rm EP}(\omega)$.

Some care is required in labeling these trajectories. At fixed frequency, the exceptional points belonging to a given family are naturally ordered by increasing perturbation radius and labeled by $k=1,2,\ldots$. This instantaneous radial rank need not provide a persistent label under frequency continuation.

We therefore introduce a continuation label $\kappa$. Taking $2M\omega=1$ as the reference frequency, $\kappa$ is defined by the radial rank $k$ at that frequency and is thereafter kept fixed under frequency continuation. A continuously followed exceptional branch originating from the $n$th family is denoted by
\begin{equation}
	\mathcal E_{n,\kappa}(\omega) = \left\{ \lambda_{\rm EP}^{(n,\kappa)}(\omega), r_{\rm EP}^{(n,\kappa)}(\omega), \epsilon_{\rm EP}^{(n,\kappa)}(\omega) \right\}.
	\label{eq:exceptional_Regge_curve}
\end{equation}

Let $\mathbf J$ denote the Jacobian of the real system $(\Re F_\lambda,\Im F_\lambda,\Im F)$ with respect to $(\Re\lambda,\Im\lambda,r_0)$. At an exceptional point, its determinant reduces to
\begin{equation}
	\det\mathbf J_{\rm EP}
	=
	|F_{\lambda\lambda}^{\rm EP}|^2
	\Im F_{r_0}^{\rm EP}.
	\label{eq:exceptional_Regge_jacobian}
\end{equation}
The implicit function theorem therefore guarantees a locally regular parametrization of the exceptional trajectory by $\omega$ whenever $F_{\lambda\lambda}^{\rm EP}\neq0$ and $\Im F_{r_0}^{\rm EP}\neq0$.

Differentiating the stationary-point and spectral conditions with respect to $\omega$ yields
\begin{subequations}
	\label{eq:exceptional_Regge_flow}
	\begin{align}
		\frac{dr_{\rm EP}}{d\omega} &= -\frac{\Im F_\omega^{\rm EP}} {\Im F_{r_0}^{\rm EP}}, \label{eq:exceptional_Regge_flow_r} \\ \frac{d\epsilon_{\rm EP}}{d\omega} &= \Re\left( F_\omega^{\rm EP} +F_{r_0}^{\rm EP} \frac{dr_{\rm EP}}{d\omega} \right), \label{eq:exceptional_Regge_flow_eps} \\ \frac{d\lambda_{\rm EP}}{d\omega} &= -\frac{ F_{\lambda\omega}^{\rm EP} +F_{\lambda r_0}^{\rm EP} \,dr_{\rm EP}/d\omega }{ F_{\lambda\lambda}^{\rm EP} }.
		\label{eq:exceptional_Regge_flow_lambda}
	\end{align}
\end{subequations}
All partial derivatives are evaluated along the exceptional trajectory. Equations~\eqref{eq:exceptional_Regge_flow} determine the local tangent to the exceptional Regge trajectory defined by Eq.~\eqref{eq:exceptional_Regge_curve}.

For both exceptional trajectories considered below, the stationary-point and reality conditions are satisfied to numerical accuracy at all sampled frequencies. Moreover, neither $F_{\lambda\lambda}^{\rm EP}$ nor $\Im F_{r_0}^{\rm EP}$ vanishes at these points, ensuring that the Jacobian determinant \eqref{eq:exceptional_Regge_jacobian} remains nonzero and that Eqs.~\eqref{eq:exceptional_Regge_flow} are locally well defined.

\begin{figure*}[htp]
	\centering
	\includegraphics[width=0.72\textwidth]
	{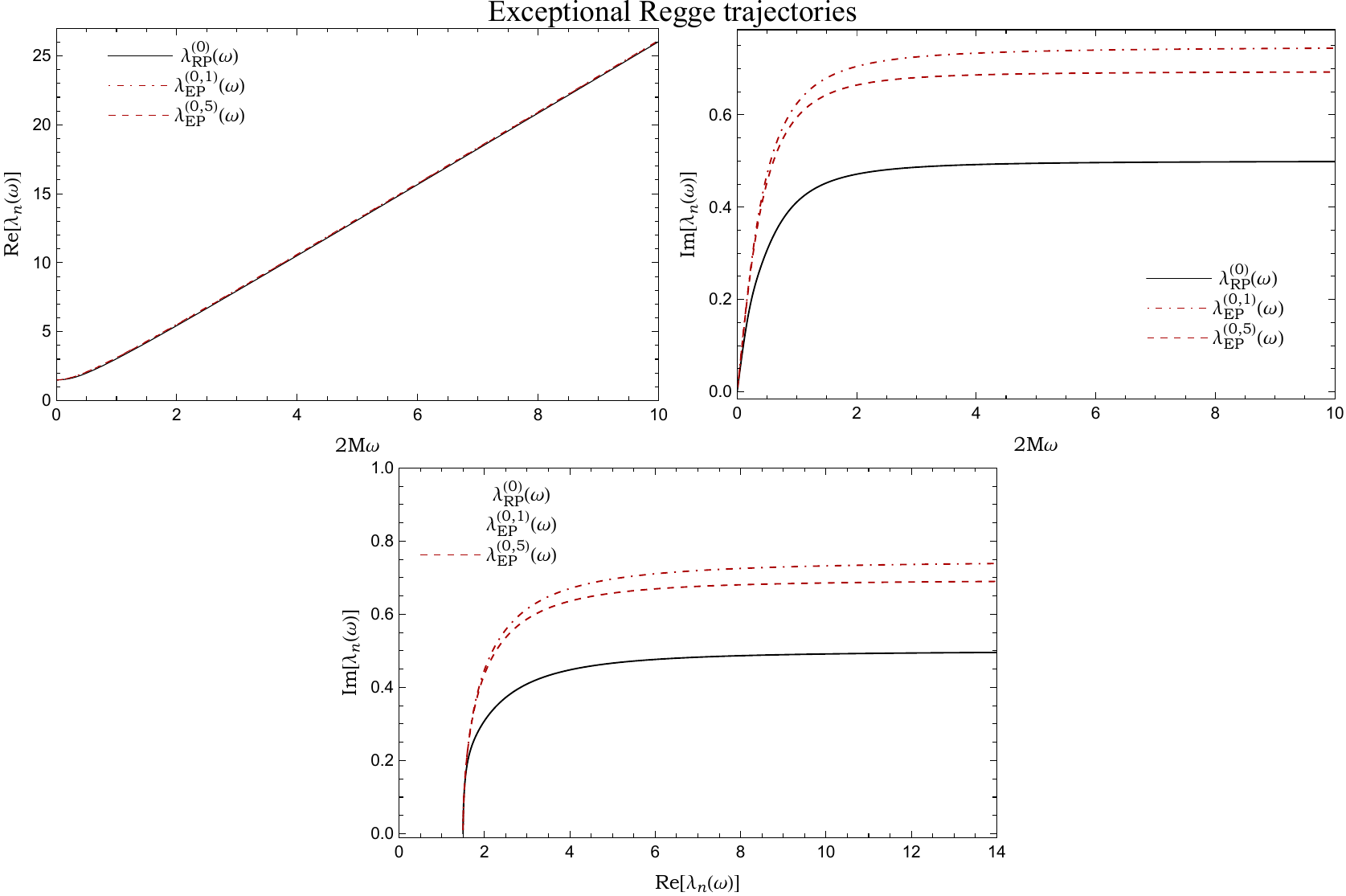}
	\caption{
		Exceptional Regge trajectories for the $n=0$ CAM family. The two exceptional branches $\mathcal E_{0,1}(\omega)$ and $\mathcal E_{0,5}(\omega)$, defined by Eq.~\eqref{eq:exceptional_Regge_curve}, are continued from their respective exceptional points at the reference frequency $2M\omega=1$ and compared with the unperturbed Schwarzschild Regge trajectory $\lambda_{\rm RP}^{(0)}(\omega)$. The upper panels show the real and imaginary parts of the trajectories as functions of $2M\omega$. The lower panel displays the corresponding curves in the complex-$\lambda$ plane.
	}
	\label{fig:exceptional_Regge_trajectories}
\end{figure*}

Figure~\ref{fig:exceptional_Regge_trajectories} shows the CAM projections of two such trajectories, initialized by the exceptional points of the $n=0$ family with $\kappa=1$ and $\kappa=5$ at $2M\omega=1$, together with the unperturbed fundamental Regge trajectory.

The real parts of the ordinary and exceptional trajectories display a similar dominant increase with frequency over the range considered. Their separation is more clearly visible in the imaginary parts, where the two exceptional trajectories remain distinct both from the ordinary Regge trajectory and from each other.

\begin{figure}[htp]
	\centering
	\includegraphics[width=0.82\columnwidth]
	{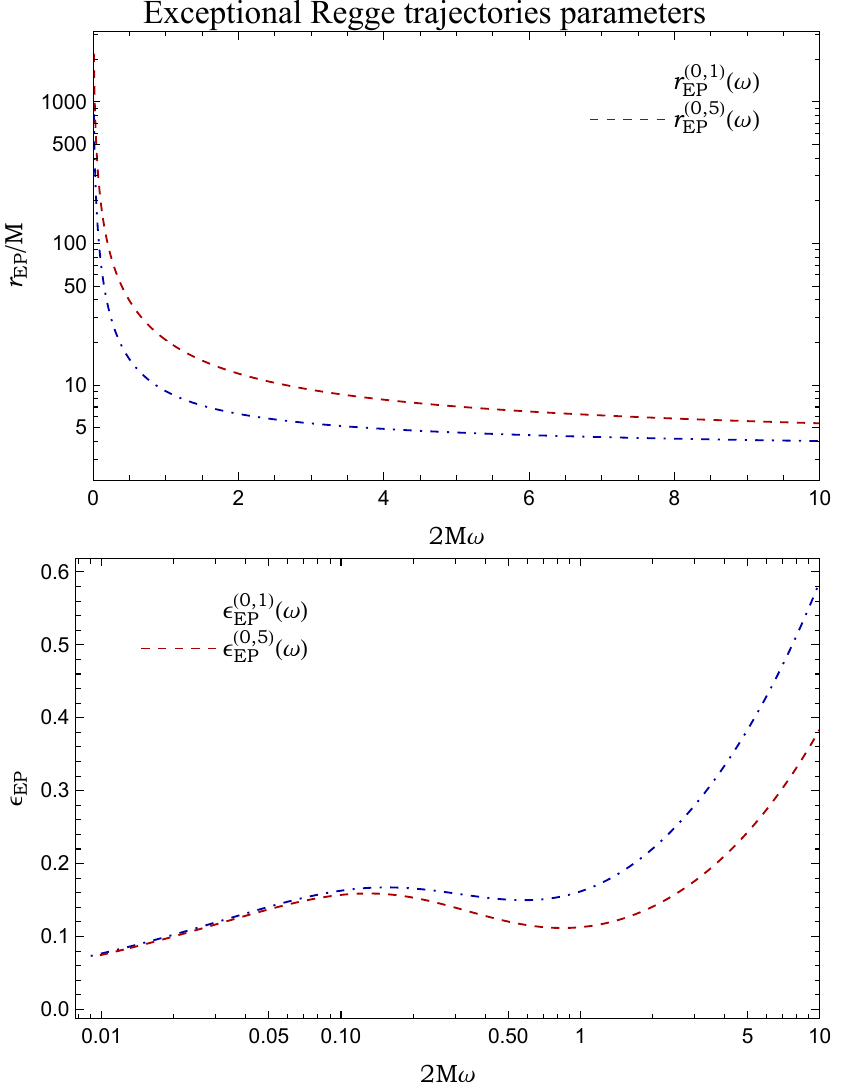}
	\caption{
		Critical parameters along the exceptional Regge trajectories $\mathcal E_{0,1}(\omega)$ and $\mathcal E_{0,5}(\omega)$ defined by Eq.~\eqref{eq:exceptional_Regge_curve}. The upper panel shows the perturbation radius $r_{\rm EP}^{(0,\kappa)}/M$, while the lower panel shows the corresponding dimensionless critical coupling $2M\epsilon_{\rm EP}^{(0,\kappa)}$. These quantities are determined by imposing the stationary-point and reality conditions of Eqs.~\eqref{eq:repelling_CAM} and \eqref{eq:EP_reality_CAM} along each branch. Both trajectories are initialized at $2M\omega=1$.
	}
	\label{fig:exceptional_Regge_parameters}
\end{figure}

Frequency continuation simultaneously determines the perturbation location and critical coupling required to maintain the degeneracy. These two components of Eq.~\eqref{eq:exceptional_Regge_curve} are shown in Fig.~\ref{fig:exceptional_Regge_parameters} for the same two exceptional trajectories.

For both exceptional trajectories, the critical radius decreases monotonically over the frequency range considered, with the $\kappa=5$ branch remaining at larger radii than the $\kappa=1$ branch. By contrast, the critical couplings exhibit a common nonmonotonic behavior, characterized by a local maximum followed by a local minimum and a subsequent increase at higher frequencies. Both critical couplings remain positive over the numerical range considered. This contrasting frequency dependence highlights the importance of retaining the full parametric description of the exceptional trajectories in Eq.~\eqref{eq:exceptional_Regge_curve}, rather than considering only their projections onto the complex-$\lambda$ plane.

% ------------------------------------------------------------
\subsection{Global connectivity of the Regge poles}
\label{subsec:global_connectivity}
% ------------------------------------------------------------

An exceptional point determines locally which two sheets of the perturbed spectrum meet, but this information alone does not identify their unperturbed Schwarzschild endpoints. To establish the global connectivity, we follow the two simple Regge poles emerging in the vicinity of an EP as the real coupling is continuously varied toward zero, keeping the frequency $\omega$ and the perturbation location $r_0=r_{\rm EP}$ fixed.

As $\epsilon\rightarrow0$, the exact spectral condition \eqref{eq:exact_spectral_CAM} reduces to the Schwarzschild Regge-pole condition. The endpoints of the two continuations can therefore be identified directly with the unperturbed Regge poles $\lambda_{\rm RP}^{(n)}$.

\begin{figure*}[htp]
	\centering
	\includegraphics[width=0.94\textwidth]
	{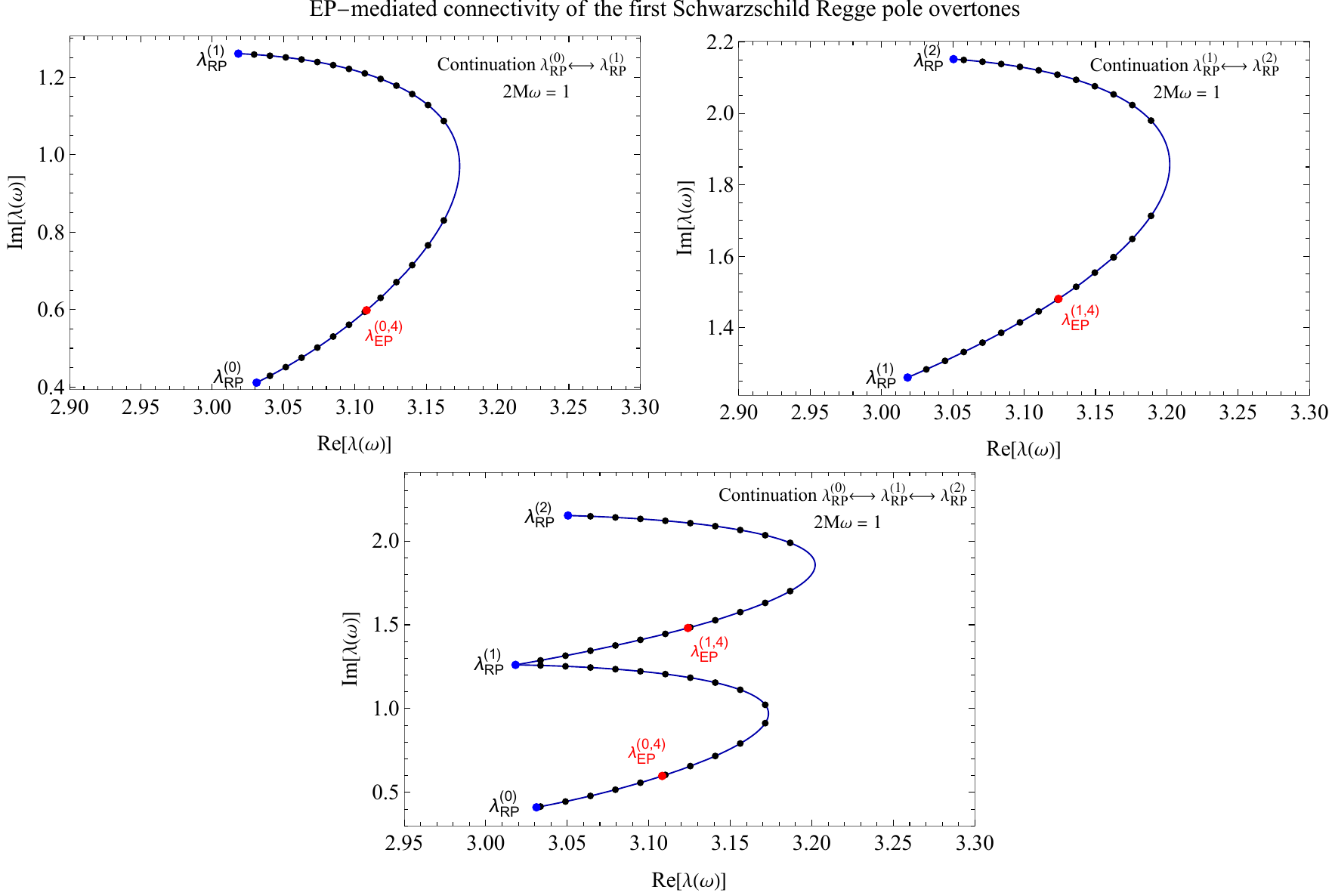}
	\caption{
		EP-mediated connectivity of the first three Schwarzschild Regge poles at $2M\omega=1$. The upper-left panel shows the two branches continued from $\lambda_{\rm EP}^{(0,4)}$ toward the unperturbed limit, where they terminate at $\lambda_{\rm RP}^{(0)}$ and $\lambda_{\rm RP}^{(1)}$. The upper-right panel shows the analogous continuation from $\lambda_{\rm EP}^{(1,4)}$, connecting $\lambda_{\rm RP}^{(1)}$ and $\lambda_{\rm RP}^{(2)}$. The lower panel superposes the two connections and displays the resulting spectral connectivity graph. Each individual continuation is obtained from the exact spectral condition \eqref{eq:exact_spectral_CAM} at fixed $\omega$ and $r_0=r_{\rm EP}$.
	}
	\label{fig:connectivity_k4_012}
\end{figure*}

We first consider the fourth exceptional point of each of the first two families at $2M\omega=1$. The two branches emerging from $\lambda_{\rm EP}^{(0,4)}$ terminate at $\lambda_{\rm RP}^{(0)}$ and $\lambda_{\rm RP}^{(1)}$, whereas those emerging from $\lambda_{\rm EP}^{(1,4)}$ terminate at $\lambda_{\rm RP}^{(1)}$ and $\lambda_{\rm RP}^{(2)}$. Figure~\ref{fig:connectivity_k4_012} displays these two continuations and their combined connectivity graph.

The lower panel should be interpreted as a connectivity graph rather than as a single continuation curve. Its two connections originate from different exceptional points, with different values of $r_{\rm EP}$ and $\epsilon_{\rm EP}$. Their superposition identifies the unperturbed Regge poles connected by the two degeneracies.

This structure is not specific to $k=4$. Repeating the continuation for the first five exceptional points of the two families gives
\begin{equation}
	\lambda_{\rm RP}^{(0)}
	\longleftrightarrow
	\lambda_{\rm EP}^{(0,k)}
	\longleftrightarrow
	\lambda_{\rm RP}^{(1)},
	\qquad k=1,\ldots,5,
	\label{eq:connectivity_family_01}
\end{equation}
and
\begin{equation}
	\lambda_{\rm RP}^{(1)}
	\longleftrightarrow
	\lambda_{\rm EP}^{(1,k)}
	\longleftrightarrow
	\lambda_{\rm RP}^{(2)},
	\qquad k=1,\ldots,5.
	\label{eq:connectivity_family_12}
\end{equation}
In all ten cases, both continuations reach $\epsilon=0$ while satisfying the exact spectral condition \eqref{eq:exact_spectral_CAM} to numerical accuracy. The endpoints obtained from different EPs within each family coincide, to numerical accuracy, with the same pair of unperturbed Regge poles.

\begin{figure}[htp]
	\centering
	\includegraphics[width=\columnwidth]
	{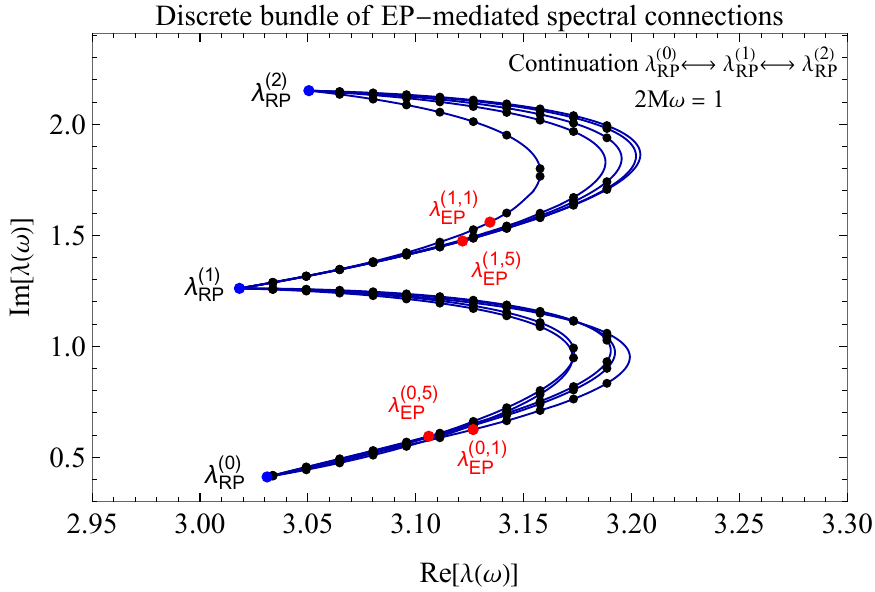}
	\caption{
		Discrete bundles of EP-mediated spectral connections at $2M\omega=1$. The first five EPs of the $n=0$ family connect $\lambda_{\rm RP}^{(0)}$ to $\lambda_{\rm RP}^{(1)}$, according to Eq.~\eqref{eq:connectivity_family_01}, whereas the first five EPs of the $n=1$ family connect $\lambda_{\rm RP}^{(1)}$ to $\lambda_{\rm RP}^{(2)}$, according to Eq.~\eqref{eq:connectivity_family_12}. Within each family, exceptional points with positive and negative critical couplings generate distinct continuation paths with the same unperturbed endpoints.
	}
	\label{fig:connectivity_bundle_012}
\end{figure}

Thus, spatially distinct exceptional points with different critical couplings generate distinct continuation paths connecting the same pair of neighboring Schwarzschild Regge poles. This connectivity is observed for both positive and negative critical couplings, as illustrated by the two bundles of spectral connections in Fig.~\ref{fig:connectivity_bundle_012}.

These results also clarify the distinction between large-distance accumulation and global connectivity. As the perturbation is moved outward along a sequence of exceptional points belonging to a given family, the EPs approach the stationary point $\lambda_\infty^{(n)}$, determined by Eq.~\eqref{eq:R_stationary_CAM}, according to the accumulation law \eqref{eq:lambda_EP_accumulation_test}. This accumulation point is not, in general, a Schwarzschild Regge pole. By contrast, when the two spectral branches associated with a fixed EP are continued toward $\epsilon=0$, their endpoints are unperturbed Regge poles.

The two limiting procedures therefore encode different spectral information. The stationary points of $\mathfrak R_{\lambda-1/2}(\omega)$ organize the large-distance distribution of the exceptional points, whereas the unperturbed Schwarzschild Regge poles provide the endpoints of the global spectral connections mediated by these degeneracies.

The numerical results obtained for $n=0,1$ and $k=1,\ldots,5$ at $2M\omega=1$ suggest the neighboring-pole connectivity pattern
\begin{equation}
	\lambda_{\rm RP}^{(n)}
	\longleftrightarrow
	\lambda_{\rm EP}^{(n,k)}
	\longleftrightarrow
	\lambda_{\rm RP}^{(n+1)}.
	\label{eq:neighboring_RP_pattern}
\end{equation}
The persistence of this pattern for higher CAM families, more distant exceptional points, and other frequencies remains an open question.

This neighboring-pole connectivity is analogous to the connectivity between adjacent Schwarzschild QNM overtones found in Ref.~\cite{OuldElHadj:2026vym}. A distinctive feature of the CAM spectrum, however, is that this connectivity coexists with an accumulation of exceptional points toward stationary points of the reflection amplitude rather than toward the unperturbed resonances themselves.

% ------------------------------------------------------------
\subsection{Asymmetry of the spectral bridges}
\label{subsec:spectral_arclength}
% ------------------------------------------------------------

The connectivity analysis identifies the two Schwarzschild Regge poles joined through a given exceptional point, but it does not quantify how the spectral migration is distributed between the two branches. We characterize this distribution by the arclength traveled by each Regge pole in the complex-$\lambda$ plane.

For an EP of family $n$ and rank $k$, at fixed $\omega$ and $r_0=r_{\rm EP}^{(n,k)}$, we parametrize the coupling by
\begin{equation}
	\epsilon(\sigma) = \sigma\epsilon_{\rm EP}^{(n,k)}, \qquad 0\leq\sigma\leq1.
	\label{eq:arclength_parameter}
\end{equation}
The two branches start at $\lambda_{\rm RP}^{(n)}$ and $\lambda_{\rm RP}^{(n+1)}$ for $\sigma=0$ and meet at $\lambda_{\rm EP}^{(n,k)}$ for $\sigma=1$. Their spectral arclengths are defined by
\begin{equation}
	L_j^{(n,k)} = \int_0^1 \left| \frac{d\lambda_j^{(n,k)}}{d\sigma} \right| d\sigma, \qquad j=n,n+1.
	\label{eq:spectral_arclength}
\end{equation}

Using the spectral-flow relation \eqref{eq:CAM_spectral_flow}, Eq.~\eqref{eq:spectral_arclength} can equivalently be written as
\begin{equation}
	L_j^{(n,k)} = |\epsilon_{\rm EP}^{(n,k)}| \int_0^1 \frac{d\sigma}{ |F_\lambda(\lambda_j^{(n,k)}(\sigma); \omega,r_{\rm EP}^{(n,k)})| }.
	\label{eq:spectral_arclength_F}
\end{equation}
Although the integrand diverges at $\sigma=1$, the square-root behavior given by Eq.~\eqref{eq:sqrt_CAM} implies that
\begin{equation}
	\left| \frac{d\lambda_j^{(n,k)}}{d\sigma} \right| \sim \left| \frac{\epsilon_{\rm EP}^{(n,k)}} {2F_{\lambda\lambda}^{\rm EP}} \right|^{1/2} (1-\sigma)^{-1/2}.
	\label{eq:arclength_EP_scaling}
\end{equation}
The singularity is therefore integrable and both spectral arclengths remain finite. Moreover, the leading behavior is identical for the two branches, so that their arclength asymmetry reflects the global geometry of the spectral connections rather than the leading local square-root behavior alone. Numerically, the arclengths defined by Eq.~\eqref{eq:spectral_arclength} are evaluated from the polygonal lengths of the continued trajectories in the complex-$\lambda$ plane, including the exceptional point itself.

Table~\ref{tab:spectral_arclengths} summarizes the arclengths of the two branches, their ratio, and the total bridge length for the first five exceptional points of the $n=0$ and $n=1$ connectivity families.
\begin{table}[htp]
	\centering
	\caption{
		Spectral arclengths for the first five exceptional points of the $n=0$ and $n=1$ connectivity families at $2M\omega=1$. For each family, $L_n^{(n,k)}$ and $L_{n+1}^{(n,k)}$ denote the arclengths of the branches originating from $\lambda_{\rm RP}^{(n)}$ and $\lambda_{\rm RP}^{(n+1)}$, respectively. The last two columns give their ratio and the total bridge length $L_{\rm bridge}^{(n,k)} = L_n^{(n,k)}+L_{n+1}^{(n,k)}$.
	}
	\label{tab:spectral_arclengths}
	\begin{tabular}{cccccc}
		\toprule
		$n$
		&
		$k$
		&
		$L_n^{(n,k)}$
		&
		$L_{n+1}^{(n,k)}$
		&
		$L_{n+1}/L_n$
		&
		$L_{\rm bridge}^{(n,k)}$
		\\
		\midrule
		0 & 1 & 0.23382 & 0.72575 & 3.104 & 0.95957 \\
		  & 2 & 0.21806 & 0.71706 & 3.288 & 0.93512 \\
		  & 3 & 0.20741 & 0.75204 & 3.626 & 0.95945 \\
		  & 4 & 0.20257 & 0.73717 & 3.639 & 0.93975 \\
		  & 5 & 0.19816 & 0.76223 & 3.846 & 0.96039 \\
		\midrule
		1 & 1 & 0.32206 & 0.61758 & 1.918 & 0.93964 \\
		  & 2 & 0.27537 & 0.69192 & 2.513 & 0.96729 \\
		  & 3 & 0.25581 & 0.72187 & 2.822 & 0.97768 \\
		  & 4 & 0.24437 & 0.74181 & 3.036 & 0.98617 \\
		  & 5 & 0.23734 & 0.75263 & 3.171 & 0.98997 \\
		\bottomrule
	\end{tabular}
\end{table}

For the $n=0$ family, the branch originating from $\lambda_{\rm RP}^{(0)}$ becomes progressively shorter as $k$ increases, with its arclength decreasing from $0.23382$ to $0.19816$. By contrast, the arclength of the complementary branch originating from $\lambda_{\rm RP}^{(1)}$ exhibits an alternating modulation superimposed on an overall increase. As a result, the total bridge length exhibits an alternating modulation but varies by less than $2.8\%$ over the five EPs considered, despite the progressive redistribution of the spectral arclength between the two branches.

For the $n=1$ family, the redistribution is monotonic for both branches. The arclength of the branch originating from $\lambda_{\rm RP}^{(1)}$ decreases from $0.32206$ to $0.23734$, whereas that of the branch originating from $\lambda_{\rm RP}^{(2)}$ increases from $0.61758$ to $0.75263$. The total bridge length consequently increases from $0.93964$ to $0.98997$. These trends quantify the geometrical differences between the two bundles of spectral connections displayed in Fig.~\ref{fig:connectivity_bundle_012}.

For all exceptional points examined in both families, the branch originating from the higher-index Schwarzschild Regge pole has the larger spectral arclength, \begin{equation} L_{n+1}^{(n,k)} > L_n^{(n,k)}. \label{eq:arclength_asymmetry} \end{equation} Moreover, the arclength ratio increases monotonically over the first five EPs, from approximately $3.10$ to $3.85$ for the $n=0$ family and from $1.92$ to $3.17$ for the $n=1$ family. Thus, the spectral bridges become increasingly asymmetric over the range of $k$ investigated, although the evolution of their total lengths differs between the two families.

Taken together, the exceptional Regge trajectories, connectivity bundles, and spectral arclengths reveal three complementary levels of global spectral organization. Frequency continuation organizes the degeneracies into exceptional Regge trajectories described by Eq.~\eqref{eq:exceptional_Regge_curve}; continuation in the perturbation strength identifies the unperturbed Regge poles connected by each EP, as expressed by Eq.~\eqref{eq:neighboring_RP_pattern}; and the spectral arclengths defined by Eq.~\eqref{eq:spectral_arclength} quantify the asymmetry of the global paths toward coalescence.

% ============================================================
\section{Regge-pole residues near exceptional points}
\label{sec:residues}
% ============================================================

The analysis developed so far has focused primarily on the positions of the Regge poles in the complex angular-momentum plane. Additional spectral information is encoded in the residues of the analytically continued scattering matrix at these poles. We now investigate the behavior of these residues as two Regge poles approach an exceptional point.

The local square-root structure established in Eq.~\eqref{eq:sqrt_CAM} gives rise to an inverse-square-root singularity in the individual Regge-pole residues. Despite this divergence, a suitable combination of the residues and the spectral separation admits a finite limit at coalescence. This limiting quantity is directly related to the second-order pole contribution to the scattering matrix at the exceptional point.

% ------------------------------------------------------------
\subsection{Residues of the perturbed Regge poles}
\label{subsec:perturbed_residues}
% ------------------------------------------------------------

The localized perturbation does not modify the asymptotic form of the Regge--Wheeler potential. The scattering amplitudes of the perturbed problem may therefore be introduced in the same manner as in the unperturbed Schwarzschild problem. The analytically continued $S$-matrix element is written as
\begin{equation}
	S_{\lambda-1/2}^{(\epsilon)}(\omega;r_0) = e^{i\pi(\lambda+1/2)} \frac{ A_{\lambda-1/2}^{(+,\epsilon)}(\omega;r_0) }{ A_{\lambda-1/2}^{(-,\epsilon)}(\omega;r_0) }.
	\label{eq:perturbed_S_matrix}
\end{equation}

A simple perturbed Regge pole $\lambda_j$ corresponds to a simple zero of $A_{\lambda-1/2}^{(-,\epsilon)}$. The residue of the analytically continued $S$ matrix at this pole is
\begin{equation}
	r_j^{(\epsilon)}(\omega;r_0) = e^{i\pi(\lambda_j+1/2)} \left[ \frac{ A_{\lambda-1/2}^{(+,\epsilon)}(\omega;r_0) }{ \partial_\lambda A_{\lambda-1/2}^{(-,\epsilon)}(\omega;r_0) } \right]_{\lambda=\lambda_j}.
	\label{eq:perturbed_Regge_residue}
\end{equation}

To relate the residue to the spectral function, we recall the exact factorization of the perturbed Wronskian,
\begin{equation}
	W_{\lambda-1/2}^{(\epsilon)}(\omega;r_0) = P(\lambda;\omega,r_0) D(\lambda,\epsilon;\omega,r_0),
	\label{eq:factorized_W_residues}
\end{equation}
where $P$ is the product of the unperturbed ingoing and outgoing solutions evaluated at the perturbation location, and $D$ is the spectral function defined in Eq.~\eqref{eq:D_CAM}.

Using $W_{\lambda-1/2}^{(\epsilon)} =2i\omega A_{\lambda-1/2}^{(-,\epsilon)}$ and differentiating Eq.~\eqref{eq:factorized_W_residues} with respect to $\lambda$ at fixed $\omega$, $\epsilon$, and $r_0$, we obtain, at a perturbed Regge pole,
\begin{equation}
	\left. \partial_\lambda A_{\lambda-1/2}^{(-,\epsilon)} \right|_{\lambda=\lambda_j} = \frac{P(\lambda_j;\omega,r_0)}{2i\omega} F_\lambda(\lambda_j;\omega,r_0),
	\label{eq:Aminus_derivative_F}
\end{equation}
where the term proportional to $\partial_\lambda P$ vanishes because $D(\lambda_j,\epsilon;\omega,r_0)=0$.

Substituting Eq.~\eqref{eq:Aminus_derivative_F} into Eq.~\eqref{eq:perturbed_Regge_residue}, we obtain
\begin{equation}
	r_j^{(\epsilon)} = e^{i\pi(\lambda_j+1/2)} \frac{ 2i\omega A_{\lambda_j-1/2}^{(+,\epsilon)} }{ P(\lambda_j;\omega,r_0) F_\lambda(\lambda_j;\omega,r_0) }.
	\label{eq:residue_F_representation}
\end{equation}
This representation makes explicit the connection between the singular behavior of the Regge-pole residues near an exceptional point and the vanishing of the spectral derivative $F_\lambda$.

% ------------------------------------------------------------
\subsection{Inverse-square-root singularity}
\label{subsec:residue_divergence}
% ------------------------------------------------------------

Consider a nondegenerate second-order exceptional point $(\lambda_{\rm EP},\epsilon_{\rm EP},r_{\rm EP})$ and the complex unfolding variable $\zeta$ introduced in Eq.~\eqref{eq:zeta_CAM}. The local spectral branches are described by the square-root normal form in Eq.~\eqref{eq:sqrt_CAM}.

Since $F_\lambda^{\rm EP}=0$, the derivative of the spectral function evaluated on either of the two nearby poles behaves, to leading order, as
\begin{equation}
	F_\lambda(\lambda_\pm;\omega,r_0) \simeq F_{\lambda\lambda}^{\rm EP} (\lambda_\pm-\lambda_{\rm EP}).
	\label{eq:F_lambda_local_EP}
\end{equation}
Provided that $P(\lambda_{\rm EP};\omega,r_{\rm EP})$ and $A_{\lambda_{\rm EP}-1/2}^{(+,\epsilon_{\rm EP})}$ are finite and nonzero, Eq.~\eqref{eq:residue_F_representation} then gives
\begin{equation}
	r_\pm \simeq \frac{K_{\rm EP}}{\lambda_\pm-\lambda_{\rm EP}},
	\label{eq:residue_local_EP}
\end{equation}
where
\begin{equation}
	K_{\rm EP} = \frac{ 2i\omega e^{i\pi(\lambda_{\rm EP}+1/2)} A_{\lambda_{\rm EP}-1/2}^{(+,\epsilon_{\rm EP})} }{ P(\lambda_{\rm EP};\omega,r_{\rm EP}) F_{\lambda\lambda}^{\rm EP} }.
	\label{eq:K_EP}
\end{equation}

Combining Eqs.~\eqref{eq:sqrt_CAM} and \eqref{eq:residue_local_EP}, we obtain
\begin{equation}
	r_\pm \simeq \pm K_{\rm EP} \left( \frac{F_{\lambda\lambda}^{\rm EP}}{2} \right)^{1/2} \zeta^{-1/2}.
	\label{eq:residue_sqrt_divergence}
\end{equation}
The individual residues therefore diverge with opposite leading contributions, reflecting the square-root coalescence of the Regge poles.

At fixed perturbation radius $r_0=r_{\rm EP}$, Eq.~\eqref{eq:residue_sqrt_divergence} implies $|r_\pm|\propto|\epsilon-\epsilon_{\rm EP}|^{-1/2}$, whereas at fixed coupling $\epsilon=\epsilon_{\rm EP}$, the corresponding scaling is $|r_\pm|\propto|r_0-r_{\rm EP}|^{-1/2}$.

% ------------------------------------------------------------
\subsection{Residue--splitting relation}
\label{subsec:residue_splitting_relation}
% ------------------------------------------------------------

The opposite singularities of the two residues combine with the vanishing Regge-pole separation to produce a finite local quantity at coalescence. Defining $\Delta r=r_+-r_-$ and $\Delta\lambda=\lambda_+-\lambda_-$, and using the local square-root structure in Eq.~\eqref{eq:sqrt_CAM} together with the residue representation \eqref{eq:residue_local_EP}, we obtain $r_-\simeq-r_+$ and $\Delta\lambda\simeq2(\lambda_+-\lambda_{\rm EP})$ at leading order, so that
\begin{equation}
	\Delta r\,\Delta\lambda \longrightarrow 4K_{\rm EP}.
	\label{eq:residue_splitting_invariant}
\end{equation}

The pole separation vanishes as $|\zeta|^{1/2}$, whereas the residue difference diverges as $|\zeta|^{-1/2}$. Numerically, this inverse relation is recovered to high accuracy, with a fitted power close to $-1$.

\begin{figure}[htp]
	\centering
	\includegraphics[width=0.90\columnwidth]
	{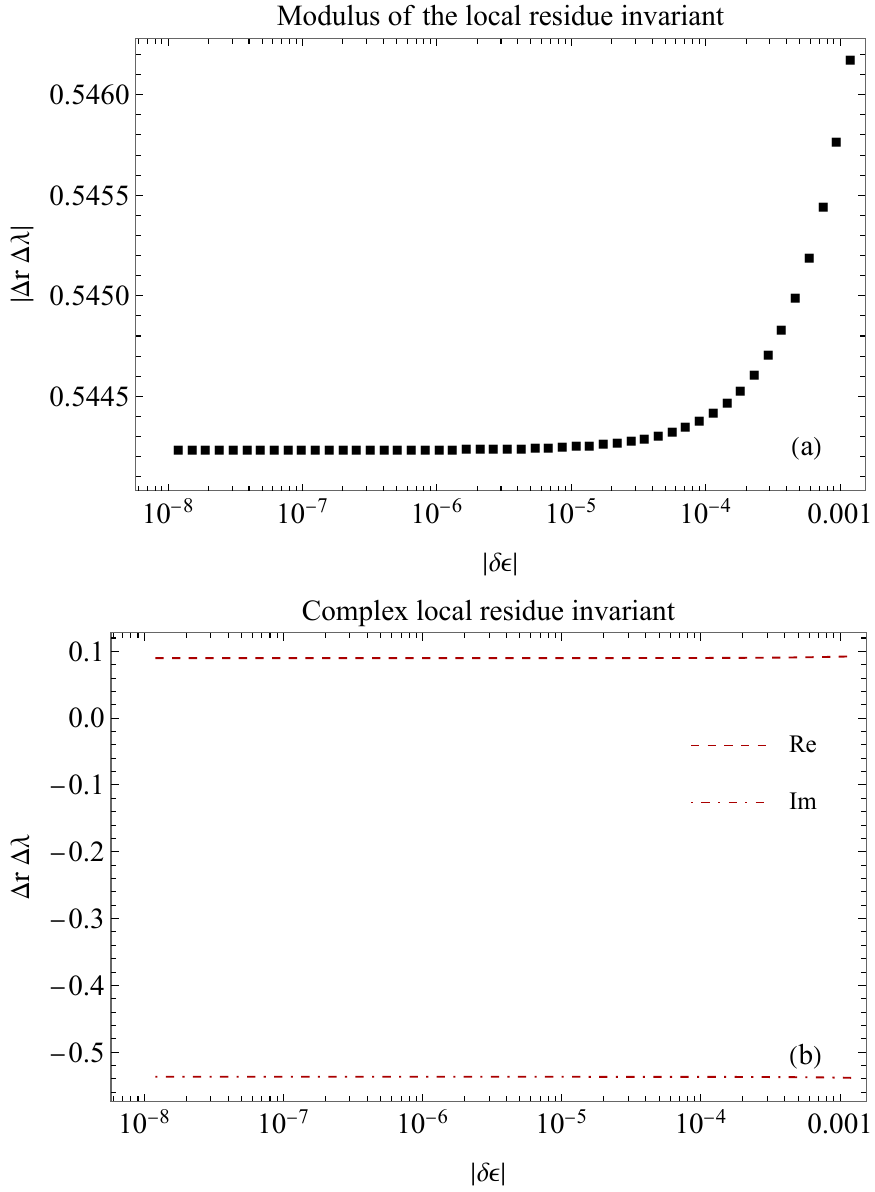}
	\caption{
		Local residue--splitting invariant near an exceptional point. Here $\Delta r=r_+-r_-$ and $\Delta\lambda=\lambda_+-\lambda_-$. Panel (a) shows the modulus $|\Delta r\,\Delta\lambda|$ as a function of the local coupling detuning $|\delta\epsilon|$. Panel (b) shows the corresponding real and imaginary parts. Their convergence toward finite plateaus confirms the cancellation between the divergent residue difference and the vanishing Regge-pole separation predicted by Eq.~\eqref{eq:residue_splitting_invariant}.
	}
	\label{fig:residue_invariant}
\end{figure}

Figure~\ref{fig:residue_invariant} provides a numerical test of the residue--splitting relation \eqref{eq:residue_splitting_invariant} at a fixed radial detuning $\delta r_0=+0.001M$. As the local coupling detuning decreases, both the modulus and the real and imaginary parts of $\Delta r\,\Delta\lambda$ approach nearly constant values. Over the smallest detunings considered, the complex plateau is approximately $0.08988-0.53676\,\ii$, with modulus $0.54423$, consistent with the leading-order prediction $\Delta r\,\Delta\lambda \simeq 4K_{\rm EP}$.

% -----------------------------------------------------------
\subsection{Lemniscate and four-leaf clover structure of the Regge-pole residues}
\label{subsec:residue_geometry}
% ------------------------------------------------------------

The local unfolding also generates a characteristic geometry in the complex residue plane. For a nonzero radial detuning $\delta r_0$, varying the real coupling no longer reaches the local branch point, and the divergence of the individual residues is regularized.

To establish the resulting geometry, we introduce the complex coefficient $C_{\rm EP}=K_{\rm EP}^2F_{\lambda\lambda}^{\rm EP}/2$. Equation~\eqref{eq:residue_sqrt_divergence}, together with the definition of $\zeta$ in Eq.~\eqref{eq:zeta_CAM}, yields
\begin{equation}
	\frac{C_{\rm EP}}{r_\pm^2} \simeq \delta\epsilon-F_{r_0}^{\rm EP}\delta r_0.
	\label{eq:residue_geometry_unfolding}
\end{equation}
At fixed radial detuning, the variation of the real coupling therefore preserves, to leading order, the imaginary part of $C_{\rm EP}/r_\pm^2$.

Writing $r_\pm=q e^{\ii\varphi}$ and $C_{\rm EP}=|C_{\rm EP}|e^{\ii\gamma}$, the imaginary part of Eq.~\eqref{eq:residue_geometry_unfolding} gives
\begin{equation}
	q^2 \simeq -\frac{|C_{\rm EP}|} {\Im F_{r_0}^{\rm EP}\delta r_0} \sin(\gamma-2\varphi).
	\label{eq:residue_lemniscate}
\end{equation}
This is the polar equation of a rotated Bernoulli lemniscate, whose two lobes correspond to the two Regge-pole residues.

Equation~\eqref{eq:residue_lemniscate} also shows that reversing the sign of $\delta r_0$ at fixed $|\delta r_0|$ is equivalent, within the local approximation, to a rotation of the lemniscate by $\pi/2$.

The superposition of the two orientations thus generates a four-leaf clover structure. Furthermore, the maximum modulus of the residues along the lemniscate is given, to leading order, by
\begin{equation}
	q_{\max} \simeq \left( \frac{|C_{\rm EP}|} {|\Im F_{r_0}^{\rm EP}|\,|\delta r_0|} \right)^{1/2}.
	\label{eq:residue_lemniscate_size}
\end{equation}
The characteristic size of the lemniscate therefore
decreases as $|\delta r_0|^{-1/2}$.

\begin{figure*}[htp]
	\centering
	\includegraphics[width=0.70\textwidth]
	{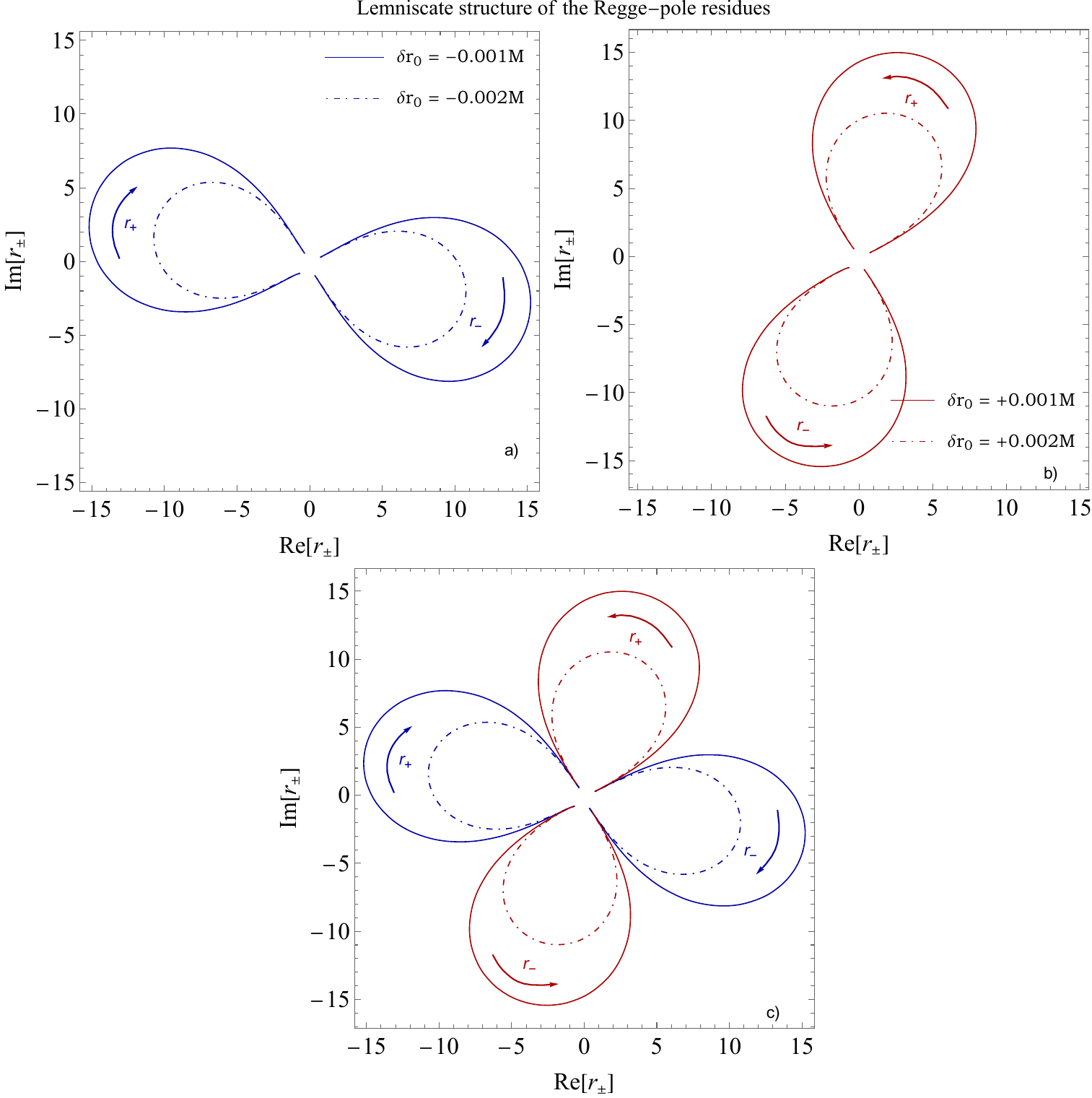}
	\caption{
		Lemniscate and four-leaf clover structure of the Regge-pole residues near an exceptional point, described locally by Eq.~\eqref{eq:residue_lemniscate}. The two complex residues $r_+$ and $r_-$ are followed as the real coupling is varied through the corresponding avoided-crossing region. Panel (a) shows the lemniscates obtained for $\delta r_0=-0.001M$ and $-0.002M$, while panel (b) shows those for $\delta r_0=+0.001M$ and $+0.002M$. Solid and dot-dashed curves correspond to the two magnitudes of the radial detuning. Panel (c) superposes the two signs of $\delta r_0$, producing the four-leaf clover pattern. Arrows indicate the direction of increasing coupling. The reduction in the size of the lemniscates at larger $|\delta r_0|$ is consistent with Eq.~\eqref{eq:residue_lemniscate_size}.
	}
	\label{fig:residue_lemniscates}
\end{figure*}

Figure~\ref{fig:residue_lemniscates} illustrates these geometrical properties for radial detunings on both sides of the exceptional point. The numerically continued residues trace the complementary lobes of a lemniscate, with relative orientations consistent with the rotation of $\pi/2$ predicted by Eq.~\eqref{eq:residue_lemniscate}. Furthermore, for both signs of the radial detuning, the ratios of the maximum sampled residue moduli obtained at $|\delta r_0|=0.001M$ and $0.002M$ agree with the predicted value $\sqrt{2}$ to within $0.6\%$, consistently with the scaling law \eqref{eq:residue_lemniscate_size}.

The lemniscate geometry is the residue-space counterpart of the hyperbolic unfoldings of the Regge-pole trajectories discussed in Sec.~\ref{subsec:hyperbolic_unfolding}. Whereas the latter follow from the square-root dependence in Eq.~\eqref{eq:sqrt_CAM}, the former arises from the inverse-square-root dependence in Eq.~\eqref{eq:residue_sqrt_divergence}. The two geometries therefore provide complementary manifestations of the same local exceptional-point structure.

% ------------------------------------------------------------
\subsection{Coalescence into a double Regge pole}
\label{subsec:double_Regge_pole}
% ------------------------------------------------------------

The divergence of the simple-pole residues reflects a change in the analytic structure of the axial $S$-matrix element at the exceptional point. At $(\epsilon,r_0)=(\epsilon_{\rm EP},r_{\rm EP})$, the incoming amplitude and its first derivative with respect to $\lambda$ vanish at $\lambda=\lambda_{\rm EP}$. Differentiating the factorization \eqref{eq:factorized_W_residues} twice with respect to $\lambda$ gives $\left.\partial_\lambda^2 A_{\lambda-1/2}^{(-,\epsilon_{\rm EP})} \right|_{\lambda=\lambda_{\rm EP}} =P(\lambda_{\rm EP};\omega,r_{\rm EP}) F_{\lambda\lambda}^{\rm EP}/(2i\omega)$, which is nonzero under the nondegeneracy conditions considered above. The incoming amplitude therefore has a double zero in the CAM plane.

Since the outgoing amplitude remains finite and nonzero at the exceptional point, the analytically continued axial $S$-matrix element \eqref{eq:perturbed_S_matrix} develops a second-order pole,
\begin{equation}
	S_{\lambda-1/2}^{(\epsilon_{\rm EP})} = \frac{2K_{\rm EP}}{(\lambda-\lambda_{\rm EP})^2} + O\!\left(\frac{1}{\lambda-\lambda_{\rm EP}}\right),
	\label{eq:S_double_pole}
\end{equation}
where $K_{\rm EP}$ is defined in Eq.~\eqref{eq:K_EP}.

The divergence of $r_+$ and $r_-$ as the exceptional point is approached should therefore be understood as the simple-pole description of a spectral structure that becomes a double Regge pole at coalescence. The individual simple-pole residues cease to be defined as separate quantities at the degeneracy, whereas the coefficient of the leading second-order singularity remains finite. According to Eq.~\eqref{eq:residue_splitting_invariant}, this coefficient is precisely one half of the limiting residue--splitting product.

The result above concerns the analytic structure of the axial $S$-matrix element. The full contribution of exceptional points to gravitational-wave scattering requires both parity sectors, since the helicity-preserving and helicity-reversing scattering amplitudes involve specific combinations of the even- and odd-parity $S$-matrix elements. A parity-complete treatment of the exceptional-point contribution to gravitational scattering will be presented elsewhere \cite{OuldElHadj:inprep}.
%
% ============================================================
\section{Discussion and conclusions}
\label{sec:discussion}
% ============================================================

In this work, we have investigated exceptional points in the complex-angular-momentum spectrum of axial gravitational perturbations of a Schwarzschild black hole in the presence of a localized perturbation of the Regge--Wheeler potential. By keeping the frequency real and treating the angular momentum as the complex spectral variable, we have uncovered several complementary levels of spectral organization, ranging from the local topology of individual exceptional points to their large-distance distribution, global connectivity, and residue structure.

A central result concerns the large-distance behavior of the repelling-point branches. For branches approaching a finite regular limit, the accumulation points $\lambda_\infty$ are stationary points of the analytically continued reflection amplitude $\mathfrak R_{\lambda-1/2}(\omega)$, as determined by Eq.~\eqref{eq:R_stationary_CAM}, rather than unperturbed Schwarzschild Regge poles. The stationary structure of the reflection amplitude therefore governs the asymptotic organization of the exceptional-point spectrum.

Writing $\mathfrak R_\infty=\rho e^{\ii\delta}$, we have shown that the modulus $\rho$ determines both the limiting critical coupling and the relative arrangement of the two interlaced EP subsequences, while the phase $\delta$ fixes their radial offsets. For branches satisfying $\rho>1$, the critical-coupling magnitude approaches a finite nonzero limit, as given by Eq.~\eqref{eq:epsilon_infinity_family_CAM}. The two opposite-sign subsequences approach the same accumulation point and share the leading $1/\mathcal R$ accumulation law \eqref{eq:lambda_EP_accumulation_test}, as well as the same leading finite-distance correction to the critical-coupling magnitude in Eq.~\eqref{eq:epsilon_saturation_CAM}. The numerical results support these asymptotic predictions through the EP spacings, radial locations, critical couplings, and accumulation in the CAM plane.

This large-distance organization differs fundamentally from that found in the Schwarzschild QNM spectrum in Ref.~\cite{OuldElHadj:2026vym}, where exceptional points accumulate toward unperturbed quasinormal frequencies while their critical-coupling magnitudes decrease exponentially with the perturbation distance. The accumulation toward stationary points of the reflection amplitude and the saturation of the critical coupling thus emerge as distinctive features of the CAM problem.

By contrast, the local spectral geometry exhibits the universal structure of a nondegenerate second-order exceptional point. The crossing and avoided-crossing configurations obtained by varying the perturbation strength and location correspond to complementary real sections of the two-sheeted spectral surface described by Eq.~\eqref{eq:sqrt_CAM}. The associated monodromy exchanges the two Regge-pole branches after one circuit around the exceptional point and restores them after two circuits.

The global spectral structure also emerges through frequency continuation. The exceptional Regge trajectories introduced in Eq.~\eqref{eq:exceptional_Regge_curve} describe continuous families of spectral degeneracies in an extended parameter space. Their local regularity is characterized by the Jacobian determinant \eqref{eq:exceptional_Regge_jacobian}, while their frequency evolution is governed by Eqs.~\eqref{eq:exceptional_Regge_flow}. Their projections onto the CAM plane remain distinct from the ordinary Schwarzschild Regge trajectories over the frequency range investigated.

Continuation in the perturbation strength identifies the unperturbed Schwarzschild Regge poles connected by each exceptional point. For the first five EPs of each of the first two families at $2M\omega=1$, we obtain the connectivity graph
\begin{equation}
	\lambda_{\rm RP}^{(0)}
	\longleftrightarrow
	\lambda_{\rm EP}^{(0,k)}
	\longleftrightarrow
	\lambda_{\rm RP}^{(1)}
	\longleftrightarrow
	\lambda_{\rm EP}^{(1,k)}
	\longleftrightarrow
	\lambda_{\rm RP}^{(2)},
	\label{eq:discussion_connectivity}
\end{equation}
with $k=1,\ldots,5$. The intermediate Regge pole $\lambda_{\rm RP}^{(1)}$ acts as a common node of the two connectivity families. Within each family, spatially distinct EPs with positive and negative critical couplings connect the same pair of neighboring Regge poles. These results suggest the neighboring-pole connectivity pattern \eqref{eq:neighboring_RP_pattern}, whose persistence beyond the families and parameters investigated here remains to be established.

The distinction between large-distance accumulation and global connectivity is therefore essential: stationary points of the reflection amplitude organize the asymptotic locations of the exceptional points, whereas the unperturbed Regge poles provide the endpoints of the spectral connections mediated by these degeneracies. The spectral arclengths defined in Eq.~\eqref{eq:spectral_arclength} further reveal a systematic asymmetry of these connections. For all the EPs examined, the branch originating from the higher-index Regge pole has the larger arclength, with the asymmetry increasing over the first five members of both families.

The Regge-pole residues provide a complementary characterization of the local singularity. Their inverse-square-root divergence, Eq.~\eqref{eq:residue_sqrt_divergence}, is compensated by the vanishing spectral separation, giving rise to the finite residue--splitting limit \eqref{eq:residue_splitting_invariant}. The inverse-square-root unfolding also generates a Bernoulli lemniscate in the complex residue plane, as described by Eq.~\eqref{eq:residue_lemniscate}. Reversing the radial detuning rotates the leading-order lemniscate by $\pi/2$, while its characteristic size scales as $|\delta r_0|^{-1/2}$ according to Eq.~\eqref{eq:residue_lemniscate_size}. The superposition of the two orientations produces the four-leaf clover structure observed numerically. At coalescence, the two simple poles merge into a second-order Regge pole of the axial $S$-matrix element, whose leading Laurent coefficient in Eq.~\eqref{eq:S_double_pole} is one half of the limiting residue--splitting product.

Taken together, these results show that exceptional points organize the perturbed CAM spectrum well beyond the local coalescence of two Regge poles. They belong to structured large-distance sequences, trace exceptional trajectories under frequency continuation, mediate repeated connections between neighboring spectral branches, and govern the transition from two simple poles to a double pole. They therefore provide a probe of the analytic structure of the black-hole scattering matrix rather than of its pole locations alone.

The present analysis is restricted to the axial sector and to a phenomenological perturbation introduced at the level of the effective radial potential, with the Schwarzschild background geometry kept fixed. Although the unperturbed Regge--Wheeler and Zerilli Regge-pole spectra are isospectral, their analytically continued scattering amplitudes retain a nontrivial parity dependence. The breaking of QNM isospectrality and the parity selectivity of exceptional points established in Ref.~\cite{OuldElHadj:2026esa} provide further motivation for investigating the corresponding phenomena in the CAM spectrum. A complete treatment of the physical gravitational scattering amplitudes consequently requires both parity sectors, their Regge-pole contributions, and the associated CAM background integrals. The extension of the present analysis to this parity-complete scattering problem, including the observable consequences of parity-dependent exceptional points, will be presented elsewhere \cite{OuldElHadj:inprep}.

Further extensions include the investigation of higher Regge-pole families and broader frequency ranges, in order to test the generality of the neighboring-pole connectivity pattern and the global organization of exceptional Regge trajectories. Replacing the delta-function perturbation by smooth localized profiles would also help distinguish the spectral properties associated with locality from those specific to the point-defect model.

Finally, extending the present construction to rotating black holes would introduce the additional spectral structure associated with rotation and azimuthal dependence. It would be particularly interesting to determine whether stationary points of the analytically continued scattering amplitudes again govern the large-distance organization of exceptional points, and whether the connectivity patterns identified here persist in the absence of spherical symmetry.

\begin{acknowledgments}
	 I thank Sam R. Dolan for an initial discussion on exceptional points and for our previous collaboration on the Schwarzschild quasinormal-mode spectrum, which motivated the present study.
\end{acknowledgments}

\bibliography{refs_axial}

\end{document}